\documentclass[a4paper,11pt,onecolumn,unpublished]{quantumarticle}
\pdfoutput=1
\usepackage[T1]{fontenc}
\usepackage[utf8]{inputenc}
\usepackage{amsmath,amssymb,amsthm,mathtools}
\usepackage{graphicx}
\usepackage{flafter}\usepackage{placeins}
\usepackage[hidelinks]{hyperref}
\newtheorem{theorem}{Theorem}[section]
\newtheorem{proposition}[theorem]{Proposition}
\newtheorem{lemma}[theorem]{Lemma}

\newcommand{\Tr}{\operatorname{Tr}}
\newcommand{\Rbar}{\overline R}
\newcommand{\OMIN}{\operatorname{OMIN}}
\begin{document}
\title{Two Inequivalent Dimensions of Quantum Steering: Maximal Separation and Interior Structure}
\author{Adam Rutkowski}
\email{adam.rutkowski@ug.edu.pl}
\affiliation{Institute of Theoretical Physics and Astrophysics,
Faculty of Mathematics, Physics and Informatics, University of Gdańsk,
80-952 Gdańsk, Poland}
\date{}
\begin{abstract}
Two operational tasks assign different entanglement dimensions to steering:
activating steering with a fixed measurement device, and reproducing a specified
assemblage when the realization may be changed.  For every local dimension $d$,
we construct finite families of binary measurements attaining both extremal pairs
$(2,d)$ and $(d,2)$.  Each separation persists on a nonempty open set, and both
boundary edges are attainable.  A sequence of noisy Clifford families moreover has activation
dimension three while its preparation dimension grows without bound.  Consequently, the
entanglement dimension needed to reveal steering with a fixed device cannot be
inferred from the minimum dimension of an exact realization of its canonical data,
or conversely.
\end{abstract}
\maketitle
\section{Introduction}\label{sec:introduction}
Quantum steering arises when Alice's local measurements on a bipartite state
prepare conditional states for Bob that admit no local hidden state model
\cite{WisemanJonesDoherty2007,QuintinoVertesiBrunner2014,UolaMoroderGuhne2014,UolaBudroniGuhnePellonpaa2015}.
For positive operator valued measurement (POVM) effects $M_{a|x}$
and a shared state $\rho_{AB}$, these
unnormalized conditional states form the \emph{assemblage}
$\sigma_{a|x}=\Tr_A[(M_{a|x}\otimes I)\rho_{AB}]$, where $x$ and $a$
denote the measurement setting and outcome. Beyond detecting entanglement,
steering can constrain its dimensionality, quantified by the Schmidt number
\cite{MoroderGittsovichHuberUolaGuhne2016,DesignolleSrivastavUolaValenciaMcCutcheonMalikBrunner2021,deGoisPlavalaSchwonnekGuhne2023}.
A pure state's \emph{Schmidt rank} is the number of nonzero terms in its
Schmidt decomposition.  The \emph{Schmidt number} of a mixed state is the smallest
integer $r$ for which it admits a convex decomposition into pure states
of Schmidt rank at most $r$~\cite{TerhalHorodecki2000}.

Dimensional constraints enter steering in two different ways. If Alice's
measurement device is fixed, the ability to activate steering is governed
by incompatibility on the subspace supporting the shared state. 
Compatibility under isometric compression has been studied in
Refs.~\cite{LoulidiNechita2021,UolaKraftDesignolleMiklinTavakoliPellonpaaGuhneBrunner2021}.
If, instead, the conditional states are prescribed but their realization
may change, the relevant question is the dimension needed for exact
measurement simulation~\cite{IoannouSekatskiDesignolleJonesUolaBrunner2022}.
The equivalence between this simulation cost and the minimum Schmidt
number of an exact realization of the assemblage obtained from a maximally
entangled state was established in
Ref.~\cite{JonesUolaCopeIoannouDesignolleSekatskiBrunner2023}.
Related work concerns instrument compatibility and Choi assemblage
preparability~\cite{KimZhangChitambarJungeLeditzky2026}, hierarchies
of compatibility and simulability~\cite{TendickBudroniQuintino2026},
factorization approaches~\cite{AchenbachBluhmLeppajarviNechitaPlavala2026},
and quantum preprocessing followed by classical postprocessing
\cite{ToriiKuangBuscemi2026}.
These developments motivate a precise question: how different can the
minimum entanglement dimensions required by the two tasks be?

We answer this question for finite families of binary measurements.
Sharp measurements realize one maximal separation, while the opposite
one combines the construction of incompatibility resistant to proper
compressions by
Zhang and Chen~\cite{ZhangChen2026} with an exact rank two simulation
constructed here. We establish that both extremal separations persist
under small perturbations of the measurement effects. Clifford families
provide a further separation, with activation dimension fixed at three
and preparation dimension unbounded. Finally, an explicit qutrit
protocol gives a possible optical illustration of the distinction.

\begin{figure}[t]
\centering
\includegraphics[width=\linewidth]{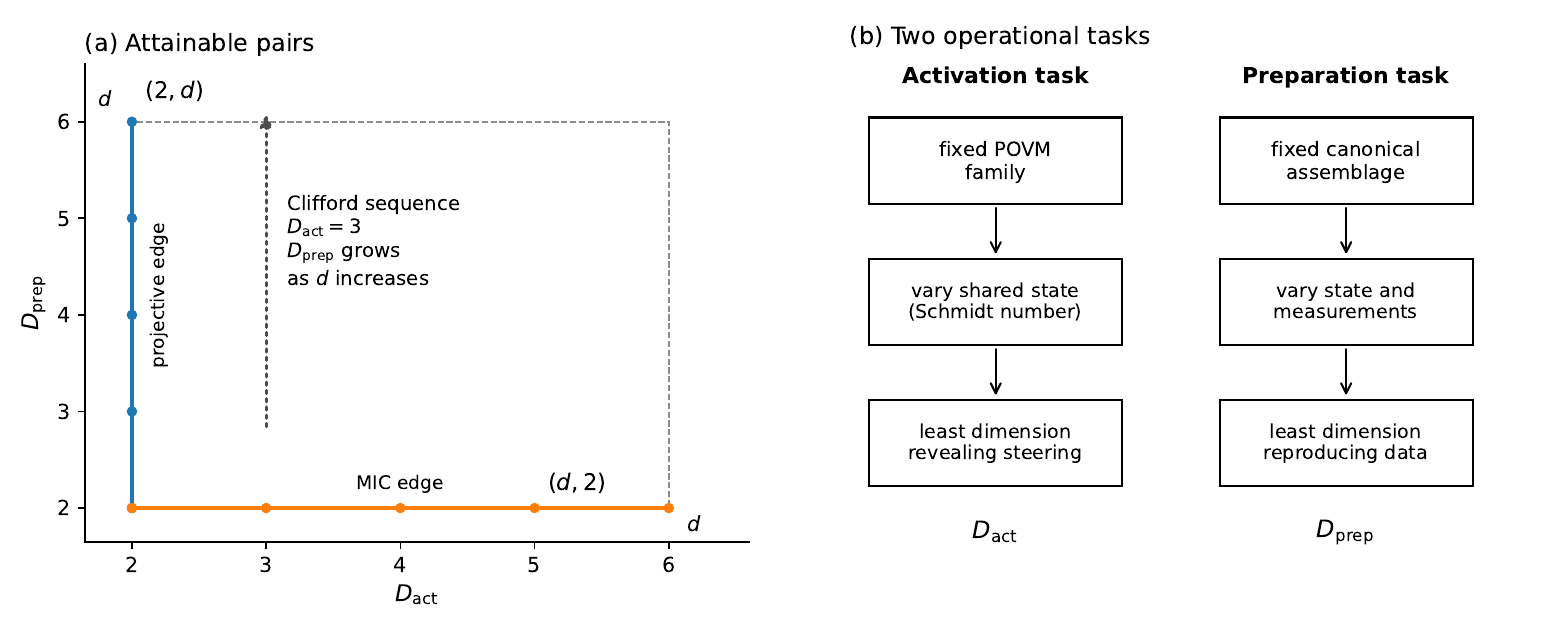}
\caption{(a) Attainable pairs $(D_{\rm act},D_{\rm prep})$:
projective and MIC based binary families realize the two boundary edges. 
Clifford families also exhibit nonminimal activation dimension.
(b) Fixed device activation and exact reproduction of the canonical
assemblage with an adjustable implementation.}
\label{fig:overview}
\end{figure}

To formalize these two tasks, fix a finite incompatible POVM family
$\mathcal M=\{M_{a|x}\}_{a,x}$ on $\mathbb C^d$.
Define $D_{\rm act}(\mathcal M)$ as the minimum Schmidt number of a
state that produces steering when Alice uses the \emph{fixed} measurements
$\mathcal M$. The \emph{canonical assemblage} is
$\sigma^{\mathcal M}_{a|x}=M_{a|x}^{T}/d$, obtained from the maximally entangled
state $|\Phi_d\rangle=d^{-1/2}\sum_{j=0}^{d-1}|jj\rangle$.
The transpose is taken in this basis. Let $D_{\rm prep}(\sigma^{\mathcal M})$ be the minimum
Schmidt number of any state reproducing this same assemblage when Alice's
measurements may be redesigned. Finally, $D_{\rm sim}(\mathcal M)$ is the least
dimension of a quantum register that simulates all POVMs in $\mathcal M$ using
a common, setting-independent preprocessing instrument followed by
branch-dependent measurements. More precisely, an $r$-dimensional simulation
consists of Kraus maps $K_\lambda:\mathbb C^d\to\mathbb C^r$ describing
a preprocessing instrument independent of the setting $x$, together with
POVMs $\{N_{a|x,\lambda}\}_a$ on the output register, such that
\[
 M_{a|x}=\sum_\lambda K_\lambda^\dagger N_{a|x,\lambda}K_\lambda,
 \qquad
 \sum_\lambda K_\lambda^\dagger K_\lambda=I_d,
 \qquad
 \operatorname{rank}K_\lambda\le r.
\]
The choice of output POVM may depend on $x$ and on the branch label
$\lambda$, but the preprocessing instrument may not depend on $x$.
The known simulability--preparability theorem
\cite{JonesUolaCopeIoannouDesignolleSekatskiBrunner2023} states
\begin{equation}
D_{\rm prep}(\sigma^{\mathcal M})=D_{\rm sim}(\mathcal M).
\label{eq:prep-sim}
\end{equation}
For an incompatible family, both $D_{\rm act}$ and $D_{\rm prep}$ lie in
$\{2,\ldots,d\}$.
Figure~\ref{fig:overview}(b) contrasts fixed device activation with exact
reproduction of the canonical assemblage under a freely redesigned realization.

A $k$-dimensional \emph{compression} of $\mathcal M$ is the POVM family
$\mathcal M^V=\{V^\dagger M_{a|x}V\}_{a,x}$ on $\mathbb C^k$,
where $V:\mathbb C^k\to\mathbb C^d$ is an isometry
($V^\dagger V=I_k$). Joint measurability means that every POVM in the
family is obtained by classical postprocessing of a common parent POVM.
Its \emph{strong compatibility dimension}
$\Rbar(\mathcal M)$~\cite{LoulidiNechita2021} is the largest integer
$k$ such that $\mathcal M^V$ is jointly measurable for \emph{every}
such $k$-dimensional isometry $V$. We prove
\begin{equation}
D_{\rm act}(\mathcal M)=\Rbar(\mathcal M)+1.
\label{eq:activation}
\end{equation}
For a pure state of Schmidt rank $k$, Alice's reduced state has
$k$-dimensional support. Only the compressed measurements matter. Thus
Schmidt number at most $\Rbar$ cannot activate steering. Conversely, an
incompatible compression of dimension $\Rbar+1$ activates steering using
a maximally entangled state on that subspace. The complete proof is given in Appendix~\ref{app:activation}.
\section{Maximal separations and their robustness}\label{sec:maximal}
In this section we establish two complementary results. First, we show that
both maximal separations between activation and preparation dimensions are
attainable, together with the corresponding boundary pairs. Second, we prove
that these maximal separations persist under sufficiently small perturbations
of the measurement effects.

For an incompatible measurement family on $\mathbb C^d$, the two operational
quantities necessarily satisfy
\begin{equation}
 2\le D_{\rm act},D_{\rm prep}\le d.
 \label{eq:universal-bounds}
\end{equation}
Indeed, Schmidt number one cannot produce steering, while a maximally
entangled state of Schmidt rank $d$ activates any incompatible family and
realizes its canonical assemblage. Consequently, the largest possible
difference of the two dimensions is $d-2$, and the largest ratio of one to
the other is $d/2$.  Both bounds can be attained in either direction.

\begin{theorem}[Maximal separations]
\label{thm:maximal-boundary}
For every integer $d\ge2$, there are finite families of \emph{binary}
measurements on $\mathbb C^d$ realizing the two pairs
\begin{equation}
 (D_{\rm act},D_{\rm prep})=(2,d),\qquad
 (D_{\rm act},D_{\rm prep})=(d,2).
 \label{eq:corners}
\end{equation}
More generally, all pairs on the two boundary edges are attainable:
\begin{equation}
 \{(2,s):2\le s\le d\}\ \cup\
 \{(r,2):2\le r\le d\}.
 \label{eq:edges}
\end{equation}
In particular, for $d>2$, neither operational dimension provides a
general upper bound on the other.
\end{theorem}
The first corner is realized by sharp measurements and the second by an
incompressible family built from a rank one minimal informationally complete
(MIC) POVM.  We explain the distinct mechanisms in turn.  The full proofs,
including the extension to the boundary pairs, are in
Appendices~\ref{app:pvm} and~\ref{app:mic}.

For a finite family $\mathcal P=\{P_{a|x}\}$ of projective measurements,
let $C^*(\mathcal P)$ be the unital $C^*$-algebra generated by its spectral
projections.  In its concrete finite dimensional representation, write
\begin{equation}
 C^*(\mathcal P)\simeq
 \bigoplus_j(M_{d_j}\otimes I_{m_j}),
 \label{eq:sharp-blocks}
\end{equation}
where $d_j$ is the size of an irreducible matrix block and $m_j$ its
multiplicity.  The following formula gives an intrinsic interpretation of
the preparation dimension of a sharp family.

\begin{proposition}
\label{prop:sharp}
For every finite projective measurement family,
\begin{equation}
 D_{\rm sim}(\mathcal P)=\max_j d_j.
 \label{eq:sharp-sim}
\end{equation}
If $\mathcal P$ is incompatible, then
\begin{equation}
 D_{\rm act}(\mathcal P)=2,
 \qquad D_{\rm prep}(\sigma^{\mathcal P})=\max_jd_j.
 \label{eq:sharp}
\end{equation}
\end{proposition}
The simulation model is that of
Refs.~\cite{IoannouSekatskiDesignolleJonesUolaBrunner2022,JonesUolaCopeIoannouDesignolleSekatskiBrunner2023}.
For sharp effects, exact simulation additionally forces each preprocessing
branch to intertwine the projections.  More explicitly, writing a branch as
$K_\lambda$ and its output effect as $N_{a|x,\lambda}$, sharpness implies
$N_{a|x,\lambda}K_\lambda=K_\lambda P_{a|x}$.
The kernel of $K_\lambda$ is therefore invariant under $C^*(\mathcal P)$,
so any nonzero branch on an irreducible block has rank at least $d_j$.
Conversely, an instrument can measure the direct sum and multiplicity labels
and transmit a register of dimension $\max_jd_j$.
For projective measurements, joint measurability is equivalent to
commutativity~\cite{HeinosaariMiyaderaZiman2016}. Hence an incompatible
family contains a two-dimensional incompatible compression.
Appendix~\ref{app:pvm} gives the complete argument.

An explicit realization of $(2,d)$ requires only $d+1$ binary settings.
With the standard basis $\{|j\rangle\}_{j=0}^{d-1}$, choose
\begin{equation}
 P_j=|j\rangle\langle j|,\qquad
 Q=|f\rangle\langle f|,\quad
 |f\rangle=d^{-1/2}\sum_{j=0}^{d-1}|j\rangle,
 \label{eq:sharp-example}
\end{equation}
and use the binary POVMs $\{P_j,I-P_j\}$ and $\{Q,I-Q\}$.
Since $P_jQP_\ell=d^{-1}|j\rangle\langle\ell|$, the projectors generate
all of $M_d$; Eq.~\eqref{eq:sharp-sim} thus gives $D_{\rm prep}=d$.
The projections $P_0,Q$ do not commute on their invariant
two dimensional span $\operatorname{span}\{|0\rangle,|f\rangle\}$, giving
$D_{\rm act}=2$.
This proves the first equality in Eq.~\eqref{eq:corners}.

The opposite corner requires the separation of two different results:
\emph{incompressible incompatibility}, established by Zhang and Chen
\cite{ZhangChen2026}, and the \emph{rank-two simulation} developed here.
The former resolved the existence question of
Ref.~\cite{UolaKraftDesignolleMiklinTavakoliPellonpaaGuhneBrunner2021}
and is connected with the incompatibility preservation problem of
Ref.~\cite{ChitambarZhang2026}.

Let $\mathcal G=\{G_0,\ldots,G_{d^2-1}\}$ be the rank one MIC constructed
in Ref.~\cite{ZhangChen2026}.  Its $d^2$ linearly independent positive
effects sum to $I_d$ and span the real vector space
$M_d^{\rm sa}:=\{H\in M_d(\mathbb C):H=H^\dagger\}$
of Hermitian $d\times d$ matrices.
For $s\ge0$ such that the following are valid effects, define the
$d^2$ binary measurements
\begin{equation}
\begin{aligned}
 \mathcal M_s&=
 \bigl\{\{G_i,I-G_i\}:1\le i<d^2\bigr\}
 \cup\bigl\{\{B_s,I-B_s\}\bigr\},\\
 B_s&=\tfrac12(I-sG_0).
\end{aligned}
\label{eq:mic}
\end{equation}
Zhang and Chen proved that $\mathcal M_s$ crosses the joint measurability
boundary at $s=1$ and, for all sufficiently small $\delta>0$,
$\mathcal M_{1+\delta}$ is incompatible on $\mathbb C^d$ but compatible
after compression to every proper subspace.  Equation~\eqref{eq:activation}
therefore gives $D_{\rm act}(\mathcal M_{1+\delta})=d$.

Our contribution is to show that \emph{the same} family remains exactly
simulable through a two dimensional quantum register even on the
incompatible side of the threshold.

\begin{lemma}[Rank two simulation of the MIC family]
\label{lem:mic-simulation}
For the above rank one MIC there exists $\varepsilon>0$ such that
$\mathcal M_{1+\delta}$ is $2$-simulable for every
$0\le\delta<\varepsilon$.
\end{lemma}

The key construction is a single setting independent preprocessing
instrument with branch effects
\begin{equation}
 E_0=G_0,\qquad
 E_{ij}=\frac{G_i+G_j}{d^2-2}
 \quad(1\le i<j\le d^2-1).
 \label{eq:branches}
\end{equation}
Every $E_{ij}$ has rank two, $E_0$ has rank one, and
$E_0+\sum_{i<j}E_{ij}=I_d$.  Thus these effects define the branch
probabilities of an instrument whose quantum outputs have dimension at most
two.  For any fixed setting $k\ge1$, assigning the subeffect
$G_k/(d^2-2)$ to each pair branch containing $k$ (and zero otherwise)
recovers $G_k$ exactly.  For the last measurement at $s=1$, assigning
$E_{ij}/2$ to every pair branch gives
$\sum_{i<j}E_{ij}/2=(I-G_0)/2=B_1$.

To pass from $s=1$ to $s=1+\delta$, we need more than this endpoint
simulation.  Write $G_i=|v_i\rangle\langle v_i|$, with the positive
weight of each effect absorbed into the vector $v_i$.
The central spanning statement is
\begin{equation}
 \sum_{1\le i<j\le d^2-1}
 \operatorname{Herm}\!\left(\operatorname{span}\{v_i,v_j\}\right)
 =M_d^{\rm sa},
 \label{eq:pair-span}
\end{equation}
where $\operatorname{Herm}(S)$ denotes the real vector space of Hermitian
operators supported on $S$, and the sum is the linear sum of these real
subspaces. A short way to see the nontrivial direction is to use
the Hermitian dual MIC operator $F_0$ defined by
$\Tr(F_0G_i)=\delta_{0i}$.  The left hand side contains all
$G_i$ with $i\ge1$ and thus has codimension at most one.  If it had
codimension one, orthogonality to every pair supported operator would force
$\langle v_i,F_0v_j\rangle=0$ for all $i,j\ge1$.
But the $v_i$, $i\ge1$, span $\mathbb C^d$ because $G_0$ is not a
projection.  This would imply $F_0=0$, a contradiction.

By Eq.~\eqref{eq:pair-span}, Hermitian perturbations $X_{ij}$ supported
on the respective pair spans can be chosen with
$\sum_{i<j}X_{ij}=-G_0/2$.  Each $E_{ij}$ is strictly positive on its
support, so for sufficiently small $\delta>0$ the perturbed subeffects
$E_{ij}/2+\delta X_{ij}$ still satisfy
\begin{equation}
 0\le\tfrac12E_{ij}+\delta X_{ij}\le E_{ij},\qquad
 \sum_{i<j}\bigl(\tfrac12E_{ij}+\delta X_{ij}\bigr)
 =B_{1+\delta}.
 \label{eq:mic-perturb}
\end{equation}
Thus all binary measurements in $\mathcal M_{1+\delta}$ are realized
by the same rank two instrument, proving the lemma.  Appendix~\ref{app:mic}
provides the complete operator order argument and an explicit choice of
a uniform perturbation radius.

For $0<\delta$ small enough to satisfy both this lemma and the
incompressibility result of Zhang and Chen, we obtain
\begin{equation}
 D_{\rm act}(\mathcal M_{1+\delta})=d,\qquad
 D_{\rm sim}(\mathcal M_{1+\delta})
 =D_{\rm prep}(\sigma^{\mathcal M_{1+\delta}})=2.
 \label{eq:mic-corner}
\end{equation}
Since an incompatible family cannot be $1$-simulable, the simulation
dimension in Eq.~\eqref{eq:mic-corner} is exactly two. This completes the
second corner of Theorem~\ref{thm:maximal-boundary}.

The remaining pairs in Eq.~\eqref{eq:edges} follow from a direct sum
principle.  For compatible or incompatible families with a common outcome
structure, adjoining a compatible measurement block does not change the
simulation dimension of an incompatible block, nor does it lower its
activation dimension.  More generally, under the conventions spelled out
in Appendix~\ref{app:mic}, direct sums satisfy
\begin{equation}
\begin{aligned}
 D_{\rm act}(\mathcal M\oplus\mathcal N)
 &=\min\{D_{\rm act}(\mathcal M),D_{\rm act}(\mathcal N)\},\\
 D_{\rm sim}(\mathcal M\oplus\mathcal N)
 &=\max\{D_{\rm sim}(\mathcal M),D_{\rm sim}(\mathcal N)\}.
\end{aligned}
\label{eq:direct-sum}
\end{equation}
Here a compatible summand is assigned $D_{\rm act}=+\infty$ when used in
the minimum, and the simulation dimension of a deterministic measurement
family is one.  Embedding the $s$-dimensional projective construction in
$\mathbb C^d$ gives $(2,s)$ and embedding the $r$-dimensional MIC construction
gives $(r,2)$.  Both extensions use binary deterministic measurements on
the orthogonal complement. Appendix~\ref{app:mic} proves the direct sum
formula and the boundary statement.
The extremal pairs in Theorem~\ref{thm:maximal-boundary} are not confined
to fine tuned projective or rank one MIC measurements.  They persist under
arbitrary sufficiently small, independent perturbations of the measurement
effects.  This is a statement about the stability of the \emph{integer-valued}
operational dimensions, rather than a bound on a particular noise robustness
measure. Noise robustness of measurement incompatibility has been
studied extensively~\cite{HeinosaariKiukasReitzner2015,DesignolleFarkasKaniewski2019}.

For $m$ binary POVMs on $\mathbb C^d$, denote their first effects by
$\mathcal E=(E_1,\ldots,E_m)$ and equip the compact space
$\mathfrak B_{d,m}=\{\mathcal E:0\le E_x\le I_d\}$ with the metric
\begin{equation}
 \|\mathcal E-\mathcal F\|_{\max}=\max_{1\le x\le m}\|E_x-F_x\|_\infty.
 \label{eq:robust-topology}
\end{equation}
Open sets below are understood relative to $\mathfrak B_{d,m}$. Thus
perturbations need not preserve projectivity, ranks, or the MIC structure.

\begin{theorem}[Stability of maximal separations]
\label{thm:robust}
For every $d\ge2$, there exist nonempty relatively open sets
$\mathcal U_-\subset\mathfrak B_{d,d+1}$ and
$\mathcal U_+\subset\mathfrak B_{d,d^2}$ such that
\begin{equation}
\begin{aligned}
 (D_{\rm act},D_{\rm prep})&=(2,d)&&\text{on }\mathcal U_-,\\
 (D_{\rm act},D_{\rm prep})&=(d,2)&&\text{on }\mathcal U_+.
\end{aligned}
\label{eq:robust-corners}
\end{equation}
\end{theorem}

The first assertion follows from two strict properties of the sharp
construction~\eqref{eq:sharp-example}.  A fixed two dimensional compression
is incompatible, and the family lies outside the set of
$(d-1)$-simulable measurements.  Both properties persist locally because
joint measurability and $r$-simulability define compact subsets of the
finite dimensional effect space.

For the less immediate second assertion, choose an incompatible MIC family
$\mathcal M=\mathcal M_{1+\delta}$ from Section~\ref{sec:maximal} with all
proper compressions compatible and $D_{\rm sim}=2$.  Let
$\mathcal T=(I_d/2,\ldots,I_d/2)$ and set
\begin{equation}
 \mathcal M^{(\eta)}=\eta\mathcal M+(1-\eta)\mathcal T,
 \qquad 0<\eta<1,
 \label{eq:robust-mix}
\end{equation}
where $\eta$ is sufficiently close to one that the mixture remains
incompatible.  Every family $\mathcal N$ within a sufficiently small
neighborhood of $\mathcal M^{(\eta)}$ can be written as
$\mathcal N=\eta\mathcal M+(1-\eta)\mathcal E$, where $\mathcal E$ is
jointly measurable: indeed, this holds whenever
\begin{equation}
 \|\mathcal N-\mathcal M^{(\eta)}\|_{\max}<\frac{1-\eta}{2d^2}.
 \label{eq:robust-radius}
\end{equation}
Consequently $\mathcal N$ remains $2$-simulable and all its proper
compressions remain compatible.  Shrinking the neighborhood once more
preserves global incompatibility, and hence the exact pair $(d,2)$.
Appendix~\ref{app:robust} proves the required compactness and uniform
compatibility ball statements and supplies the full argument.
\section{Interior structure from Clifford measurements}\label{sec:interior}
The maximal separations in Section~\ref{sec:maximal} describe the boundary
of the attainable dimension pairs. We now examine a complementary phenomenon:
a fixed activation dimension larger than two coexisting with an unbounded
preparation dimension. Our construction uses Clifford observables, whose
connections with measurement compatibility and steering inequalities are
well established~\cite{BluhmNechita2018,BluhmNechita2022,MarciniakRutkowskiYinHorodeckiHorodecki2015}.
More recent work treats related free spectrahedral inclusion constants
\cite{BluhmEvertKlepMagronNechita2026} and the incompatibility
robustness of anticommuting observables~\cite{Designolle2026MostIncompatible}.
The distinction established here concerns the \emph{finite compression level}
and the Schmidt number of an \emph{exact preparation}.

Let $g\ge5$ and let $\Gamma_1,\ldots,\Gamma_g$ be pairwise anticommuting
self adjoint unitaries in an irreducible representation on $\mathbb C^d$,
where $d=2^{\lfloor g/2\rfloor}$. Consider the noisy binary measurements
\begin{equation}
 M_{\pm|i}^{(t)}=\tfrac12(I_d\pm t\Gamma_i),
 \qquad 0\le t\le1,\quad i=1,\ldots,g.
 \label{eq:clifford-ray}
\end{equation}
For $1\le k\le d$, denote by $t_k(g)$ the largest visibility $t$ for
which the family in Eq.~\eqref{eq:clifford-ray} remains jointly measurable
after \emph{every} $k$-dimensional isometric compression. Thus $t_k(g)$
is a threshold for compatibility on all subspaces of the specified dimension,
not the threshold for selecting $k$ of the $g$ measurement settings.

The relevant finite level matrix diamond and its Clifford norm are
\begin{align}
 \mathcal D_{\diamond,g}(k)
 &=\left\{X=(X_i)_{i=1}^g:\ X_i=X_i^\dagger\in M_k,\right.\nonumber\\[-2pt]
 &\hspace{22mm}\left.\left\|\sum_{i=1}^g\varepsilon_iX_i\right\|_\infty\le1
 \quad\forall\varepsilon\in\{\pm1\}^g\right\},\label{eq:clifford-diamond}\\
 C_{g,k}&=\sup_{X\in\mathcal D_{\diamond,g}(k)}
 \left\|\sum_{i=1}^g X_i\otimes\Gamma_i^T\right\|_\infty.
 \label{eq:clifford-constant}
\end{align}
Here the transpose refers to the basis used for the canonical assemblage.
The matrix diamond characterization of binary joint measurability
\cite{BluhmNechita2018} gives $t_k(g)=C_{g,k}^{-1}$
(a proof is included in
Appendix~\ref{app:clifford}).

\begin{theorem}[Strict Clifford compression level separation]
\label{thm:clifford-threshold}
For every $g\ge5$,
\begin{equation}
 C_{g,2}=\sqrt3,\qquad C_{g,3}>\sqrt3,
 \qquad t_3(g)<t_2(g)=\frac1{\sqrt3}.
 \label{eq:clifford-level-gap}
\end{equation}
Consequently, at $t=1/\sqrt3$, all two dimensional compressions of
Eq.~\eqref{eq:clifford-ray} are jointly measurable, but at least one
three dimensional compression is incompatible. The activation dimension
of this family is therefore exactly $D_{\rm act}=3$.
\end{theorem}

The equality $C_{g,2}=\sqrt3$ follows from the Pauli decomposition of
$2\times2$ Hermitian matrices and a matching test tuple of three Pauli
observables. The strict third level inequality is \emph{not} inferred from
numerical optimization: an explicit five generator tuple of $3\times3$
Hermitian matrices satisfies all $32$ matrix diamond constraints, while an
test vector with Gaussian integer entries gives the exact rational certificate
\begin{equation}
 \left\|\sum_{i=1}^5 X_i\otimes\Gamma_i^T\right\|_\infty
 \ \ge\ \frac{w^*Zw}{w^*w}\ >\ \frac{17327}{10000}\ >\ \sqrt3,
 \qquad Z=\sum_{i=1}^5X_i\otimes\Gamma_i^T.
 \label{eq:clifford-certificate}
\end{equation}
Setting the remaining $X_i$ to zero embeds this certificate for every
$g>5$. The matrices, the vector $w$, and the exact arithmetic
verification are given in Appendix~\ref{app:clifford}.
The activation statement then follows from Eq.~\eqref{eq:activation}.

For a dichotomic assemblage $\sigma=\{\sigma_{\pm|i}\}_{i=1}^g$,
consider the linear functional
\begin{equation}
 F_g(\sigma)=\sum_{i=1}^g
 \Tr\!\left[\Gamma_i^T(\sigma_{+|i}-\sigma_{-|i})\right].
 \label{eq:witness}
\end{equation}
An assemblage is called \emph{$r$-preparable} if it admits a realization
with a shared bipartite state of Schmidt number at most $r$, Alice's
measurements may be chosen freely.

\begin{proposition}[Schmidt number witness]
\label{prop:clifford-witness}
For every $r$-preparable assemblage,
\begin{equation}
 |F_g(\sigma)|\le r\sqrt g.
 \label{eq:clifford-witness-bound}
\end{equation}
For the canonical assemblage of Eq.~\eqref{eq:clifford-ray},
$F_g(\sigma^{(t)})=gt$, and hence
\begin{equation}
 D_{\rm prep}(\sigma^{(t)})\ge\lceil t\sqrt g\rceil.
 \label{eq:clifford-prep-bound}
\end{equation}
\end{proposition}

Here is the key geometric step. For a pure preparation of Schmidt rank
$s\le r$, the vectors $(I\otimes\Gamma_i^T)|\psi\rangle$ form an
orthonormal family in the \emph{real} Hilbert space underlying the
bipartite system. The vectors obtained by applying Alice's Hermitian
measurement observables belong to a real subspace of dimension at most
$s^2$. The Cauchy--Schwarz and Bessel inequalities consequently give
$|F_g|\le s\sqrt g$. Convexity extends the bound to mixed states of
Schmidt number at most $r$. Appendix~\ref{app:clifford} gives the full
argument, including the treatment of the support of Alice's reduced
state. This is a dimension witness for \emph{preparation}, distinct from
the fixed measurement compatibility criterion used above.
Related Schmidt number certification with sequences of simple single qubit
observables has been studied in
Ref.~\cite{GoelBernalCobucciMcCutcheonMalikTavakoli2026}. Here the
witness is used to separate two exact operational dimensions.

Combining Theorem~\ref{thm:clifford-threshold} with
Proposition~\ref{prop:clifford-witness} at $t=1/\sqrt3$ gives
\begin{equation}
 D_{\rm act}=3,\qquad
 D_{\rm prep}\ge\left\lceil\sqrt{g/3}\right\rceil,
 \qquad g\ge5.
 \label{eq:interior}
\end{equation}
Thus, for every integer $R$, a sufficiently large finite Clifford
family has $D_{\rm act}=3$ and $D_{\rm prep}\ge R$. In particular,
the bound already implies $D_{\rm prep}\ge3$ for $g\ge13$.
Equation~\eqref{eq:interior} is only a \emph{lower bound} on $D_{\rm prep}$:
it neither determines that dimension exactly nor establishes that every
constructed pair is strictly interior to the full attainable diagram.
It does establish unbounded preparation cost at the fixed, nonminimal
activation dimension $D_{\rm act}=3$.
\section{Operational implications and qutrit implementation}\label{sec:optics}
\begin{figure}[t]
\centering
\includegraphics[width=\linewidth]{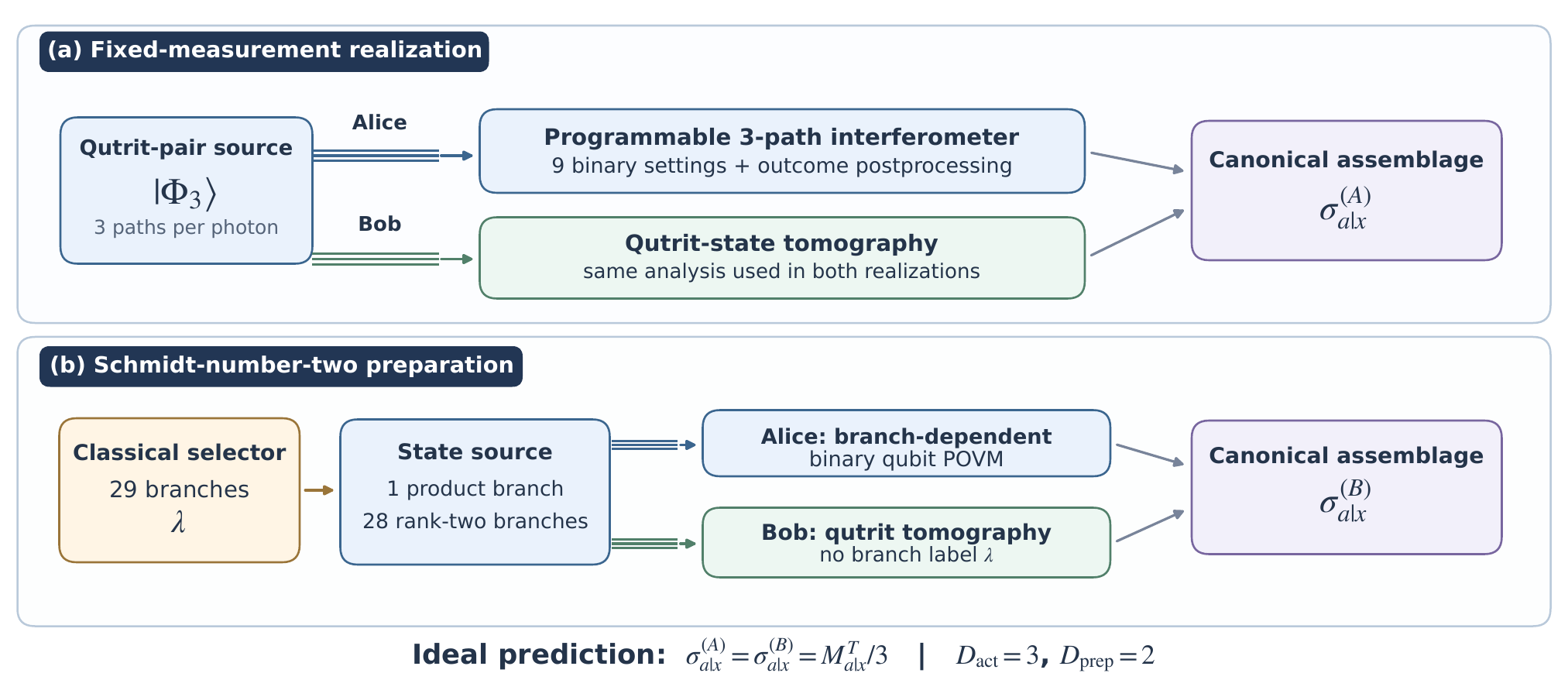}
\caption{Proposed optical protocol for
$(D_{\rm act},D_{\rm prep})=(3,2)$.  (a) A qutrit entangled source with nine
fixed binary measurements.  (b) An alternative preparation using one product
branch and 28 Schmidt rank two branches.  Bob performs the same qutrit
tomography in both arrangements. Ideally,
$\sigma^{(A)}_{a|x}=\sigma^{(B)}_{a|x}=M_{a|x}^{T}/3$.
Explicit branch states, weights, and measurement effects are given in
Appendix~\ref{app:optics}.
}
\label{fig:optical}
\end{figure}
For an explicit qutrit realization of the $(d,2)$ corner, take the Hesse
symmetric informationally complete POVM as the rank one MIC in
Eq.~\eqref{eq:mic}, with $d=3$ and $\delta=1/4$.
Figure~\ref{fig:optical} sketches a possible photonic realization.  Each qutrit
is encoded in three spatial modes of a single photon, an approach supported by
existing demonstrations of path entangled qutrits and their tomography
\cite{LuXiaChenEtAl2020,PimentaMarquesMacielEtAl2013}.
In the first arrangement, Alice and Bob share
$|\Phi_3\rangle=(|00\rangle+|11\rangle+|22\rangle)/\sqrt3$.
Alice implements nine binary effects using mode interferometry and classical
outcome postprocessing, while Bob reconstructs the conditional qutrit states.

In a second arrangement, a classical controller selects one of 29 branches:
one product state branch and 28 branches with Schmidt rank two.
The latter are all locally unitarily equivalent to
$\sqrt3|00\rangle/2+|11\rangle/2$.
Branch dependent local transformations and binary qubit measurements yield
\emph{exactly the same} canonical assemblage, with no access to the branch
label required by Bob.  The required optical ingredients have experimental precedents,
including qutrit SIC measurements~\cite{MedendorpTorresRuizShalmEtAl2011}.
The desired observable is agreement of the two
reconstructed assemblages, together with a steering test for the measured
data.  The impossibility of activation with Schmidt number two for the
\emph{fixed} qutrit measurements follows from our theorem.  Detector losses and quantitative noise thresholds
are left to a future implementation.

\FloatBarrier
The distinction between the two dimensions is operational: activation
minimizes the Schmidt number while holding Alice's measurements fixed,
whereas preparation minimizes it over all realizations of one canonical
assemblage. These costs admit no general ordering, even for binary
measurements. The stability result shows that this failure of ordering
is not restricted to precisely projective or MIC effects. Moreover, the
Clifford construction demonstrates that a preparation cost growing
without bound is compatible with a fixed activation dimension of three. 
The witness provides a lower bound on that cost.

The proposed qutrit protocol makes the distinction concrete: two ideal
implementations reproduce the same conditional states, although the
activation requirement for the original fixed measurements is different
from the minimum preparation cost. Agreement of reconstructed assemblages
would test the proposed implementations. It would not, by finite sampling,
verify the impossibility of activation with \emph{any} state of
Schmidt number at most two for the fixed device. Our results concern exact finite dimensional
relations, not quantitative loss tolerant experimental thresholds or a
complete classification of attainable dimension pairs.

\appendix
\section{Activation dimension}\label{app:activation}

We prove the activation dimension identity in
Eq.~\eqref{eq:activation} for an arbitrary finite incompatible POVM family
$\mathcal M=\{M_{a|x}\}_{a,x}$ on $\mathbb C^d$.
Recall from the Introduction that $\Rbar(\mathcal M)$ is the largest
integer $r$ for which every $r$-dimensional isometric compression of
$\mathcal M$ is jointly measurable.

\begin{proof}[Proof of Eq.~\eqref{eq:activation}]
Set $r=\Rbar(\mathcal M)$.  Let $\rho_{AB}$ have Schmidt number at
most $r$, and choose a decomposition
\[
 \rho_{AB}=\sum_\lambda p_\lambda
 |\psi_\lambda\rangle\langle\psi_\lambda|,
\]
where each $|\psi_\lambda\rangle$ has Schmidt rank
$s_\lambda\le r$.  For every pure state component, write
\[
 |\psi_\lambda\rangle
 =\sum_{j=1}^{s_\lambda}\sqrt{\mu_j^{(\lambda)}}
 V_\lambda|j\rangle\otimes W_\lambda|j\rangle,
\]
where $V_\lambda:\mathbb C^{s_\lambda}\to\mathbb C^d$ and
$W_\lambda$ are isometries, and set
$D_\lambda=\operatorname{diag}
(\sqrt{\mu_1^{(\lambda)}},\ldots,\sqrt{\mu_{s_\lambda}^{(\lambda)}})$.
The conditional state on Bob's side is
\begin{equation}
 \sigma_{a|x}^{(\lambda)}
 =W_\lambda D_\lambda
 (V_\lambda^\dagger M_{a|x}V_\lambda)^T
 D_\lambda W_\lambda^\dagger.
 \label{eq:app-act-assemblage}
\end{equation}
Every $s_\lambda$-dimensional compression is jointly measurable:
when $s_\lambda<r$, extend $V_\lambda$ to an $r$-dimensional
isometry and compress its parent POVM back to the support of
$V_\lambda$.  Thus there is a parent POVM $\{G_\omega^{(\lambda)}\}_\omega$
and conditional probabilities $p(a|x,\omega,\lambda)$ such that
\[
 V_\lambda^\dagger M_{a|x}V_\lambda
 =\sum_\omega p(a|x,\omega,\lambda)
 G_\omega^{(\lambda)}.
\]
Defining unnormalized positive operators
\[
 \tau_\omega^{(\lambda)}
 =W_\lambda D_\lambda(G_\omega^{(\lambda)})^T
 D_\lambda W_\lambda^\dagger,
\]
Eq.~\eqref{eq:app-act-assemblage} becomes a local hidden state
(LHS) decomposition.  Convexly combining the pure state components
provides an LHS model for the assemblage of $\rho_{AB}$.  Consequently
no state of Schmidt number at most $r$ can activate steering, so
$D_{\rm act}(\mathcal M)\ge r+1$.

Conversely, maximality of $r$ implies the existence of an isometry
$V:\mathbb C^{r+1}\to\mathbb C^d$ for which
$V^\dagger\mathcal M V$ is incompatible.  A maximally entangled
state of Schmidt rank $r+1$ supported on this subspace produces
\[
 \sigma_{a|x}
 =\frac1{r+1}(V^\dagger M_{a|x}V)^T.
\]
The incompatibility steering correspondence
\cite{UolaMoroderGuhne2014,QuintinoVertesiBrunner2014}
shows that this assemblage is steerable.  Hence
$D_{\rm act}(\mathcal M)\le r+1$, completing the proof.
\end{proof}

For binary measurement families, the same statement admits an
operator system formulation used in Appendix~\ref{app:clifford}.
Let $g$ denote the number of binary settings and let $V_g$ be the
function system spanned by the constant function $e_0=1$ and the
coordinate functions $e_i(\varepsilon)=\varepsilon_i$ on
$\{\pm1\}^g$.  Its minimal operator system structure is denoted by
$\OMIN(V_g)$.

\begin{proposition}[Binary finite level criterion]
\label{prop:act-finite-level}
If $M_{\pm|i}=\tfrac12(I\pm A_i)$ and the unital map
$\beta_{\mathcal M}:\OMIN(V_g)\to M_d$ is defined by
$\beta_{\mathcal M}(e_0)=I_d$ and
$\beta_{\mathcal M}(e_i)=A_i$, then
\[
 D_{\rm act}(\mathcal M)
 =\min\{k:\beta_{\mathcal M}\text{ is not }k\text{-positive}\},
 \qquad
 \Rbar(\mathcal M)
 =\max\{k:\beta_{\mathcal M}\text{ is }k\text{-positive}\}.
\]
\end{proposition}
\begin{proof}
The binary matrix diamond criterion
\cite{BluhmNechita2018} equates $k$-positivity of
$\beta_{\mathcal M}$ with joint measurability of every
$k$-dimensional compression.  The second formula therefore follows
from the definition of $\Rbar$, and the first follows from
Eq.~\eqref{eq:activation}.
\end{proof}

\section{Projective measurements and sharp effects}\label{app:pvm}

\begin{proof}[Proof of the simulation formula in Proposition~\ref{prop:sharp}]
Assume first that \(\mathcal P\) is \(r\)-simulable.  In instrument form,
\begin{equation}
P_{a|x}
 =
 \sum_\lambda K_\lambda^*N_{a|x,\lambda}K_\lambda,
 \qquad
 \sum_\lambda K_\lambda^*K_\lambda=I,
 \qquad
 \operatorname{rank}K_\lambda\le r.
\label{eq:appendix-source-2}
\end{equation}
Fix one projection \(P=P_{a|x}\).  If \(v\in\ker P\), positivity of the summands gives
\[
 N_{a|x,\lambda}K_\lambda v=0.
\]
If \(v\in\operatorname{ran}P\), apply the same argument to \(I-P\) to obtain
\[
 N_{a|x,\lambda}K_\lambda v=K_\lambda v.
\]
Therefore
\begin{equation}
N_{a|x,\lambda}K_\lambda=K_\lambda P_{a|x}.
\label{eq:appendix-source-3}
\end{equation}
Thus \(\ker K_\lambda\) is invariant under the algebra
\(C^*(\mathcal P)\) defined in Eq.~\eqref{eq:sharp-blocks}.

Fix an irreducible copy
\(\mathcal H_{j,\mu}\simeq\mathbb C^{d_j}\).  On this copy,
\(\ker K_\lambda\) is either \(0\) or the whole space.  Since
\(\sum_\lambda K_\lambda^*K_\lambda=I\), at least one \(K_\lambda\) is nonzero on
every such copy, hence injective there.  Consequently
\[
 r\ge\operatorname{rank}K_\lambda\ge d_j.
\]
Thus \(r\ge\max_jd_j\).

For the converse put \(D=\max_jd_j\). In the block decomposition
\eqref{eq:sharp-blocks}, let \(\Pi_j\) be the central projection onto
\(\mathbb C^{d_j}\otimes\mathbb C^{m_j}\). Choose an orthonormal basis
\(\{|\mu\rangle\}_{\mu=1}^{m_j}\) for each multiplicity space and an
isometry \(W_j:\mathbb C^{d_j}\to\mathbb C^D\). Define
\[
 K_{j,\mu}
 =
 W_j(I_{d_j}\otimes\langle\mu|)\Pi_j.
\]
Then
\[
 \sum_{j,\mu}K_{j,\mu}^*K_{j,\mu}=I_d,
 \qquad
 \operatorname{rank}K_{j,\mu}=d_j\le D.
\]
Since every sharp effect is
\[
 P_{a|x}=\bigoplus_j(P_{a|x}^{(j)}\otimes I_{m_j}),
\]
take the simulator POVM on \(\mathbb C^D\) to equal
\(W_jP_{a|x}^{(j)}W_j^*\) on the image of \(W_j\), with an arbitrary POVM
completion on the unused orthogonal complement. Then
\[
 P_{a|x}
 =
 \sum_{j,\mu}
 K_{j,\mu}^*N_{a|x,j,\mu}K_{j,\mu}.
\]
Hence \(D_{\rm sim}\le D\).
\end{proof}

\begin{proof}[Proof of the activation statement in Proposition~\ref{prop:sharp}]
For projective measurements, joint measurability is equivalent to pairwise
commutativity of all spectral projections~\cite{HeinosaariMiyaderaZiman2016}.  Hence an incompatible family contains
two noncommuting projections \(P,Q\).  By the two projection decomposition, there is
a two dimensional reducing block on which, in a suitable basis,
\[
 P=
 \begin{pmatrix}
 1&0\\
 0&0
 \end{pmatrix},
 \qquad
 Q=
 \begin{pmatrix}
 \lambda&\sqrt{\lambda(1-\lambda)}\\
 \sqrt{\lambda(1-\lambda)}&1-\lambda
 \end{pmatrix},
 \qquad
 0<\lambda<1.
\]
The compressed projections do not commute and therefore are incompatible.  Hence
incompatibility is already visible on a two dimensional compression, so
\(D_{\rm act}=2\).
\end{proof}

\section{MIC based rank two simulation and boundary pairs}\label{app:mic}

The universal bounds are stated in Eq.~\eqref{eq:universal-bounds}.
The projective construction giving the pair $(2,d)$ is established in
Section~\ref{sec:maximal} and Appendix~\ref{app:pvm}.
We now prove the opposite corner and complete the attainable boundary.

Let
\[
\mathcal G=\{G_0,G_1,\ldots,G_{d^2-1}\}
\]
be the rank one MIC constructed by Zhang and Chen~\cite{ZhangChen2026}.
Its effects are linearly independent, sum to \(I_d\), and \(G_0\) is not a projection. Define
\[
B_s=\frac{I_d-sG_0}{2}
\]
and
\[
\mathcal M_s
=
\bigl\{\{G_i,I-G_i\}:i=1,\ldots,d^2-1\bigr\}
\cup
\bigl\{\{B_s,I-B_s\}\bigr\}.
\]
We invoke, rather than reprove, Zhang and Chen's result
\cite{ZhangChen2026} that \(\mathcal M_s\) is compatible exactly for
\(s\le1\), and that for every \(d\) and all sufficiently small
\(\delta>0\), \(\mathcal M_{1+\delta}\) is compatible after compression to every
proper subspace.

\begin{proof}[Proof of Lemma~\ref{lem:mic-simulation}]
Put
\[
 N=d^2-1,
 \qquad
 w=\frac1{N-1}=\frac1{d^2-2}.
\]
For every pair \(1\le i<j\le N\), define
\begin{equation}
E_{ij}=w(G_i+G_j),
 \qquad
 E_0=G_0.
\label{eq:appendix-source-8}
\end{equation}
Since each \(G_i\), \(i\ge1\), occurs in exactly \(N-1\) pairs,
\begin{equation}
E_0+\sum_{1\le i<j\le N}E_{ij}
 =
 G_0+\sum_{i=1}^{N}G_i
 =I_d.
\label{eq:appendix-source-9}
\end{equation}
Every \(E_{ij}\) has rank at most two and \(E_0\) has rank one.  Choose Kraus
operators into a two dimensional output space satisfying
\[
 K_\lambda^*K_\lambda=E_\lambda.
\]
Equation \eqref{eq:appendix-source-9} makes these Kraus operators a trace preserving preprocessing
instrument, and every branch has quantum output dimension at most two.

We first reproduce the fixed binary measurements.  For a fixed
\(k\in\{1,\ldots,N\}\), assign to the branch \((i,j)\) the positive operator
\begin{equation}
H_{k|ij}
 =
 \begin{cases}
 wG_k,&k\in\{i,j\},\\
 0,&k\notin\{i,j\},
 \end{cases}
 \qquad
 H_{k|0}=0.
\label{eq:appendix-source-10}
\end{equation}
Clearly
\[
 0\le H_{k|ij}\le E_{ij},
\]
and
\begin{equation}
\sum_{i<j}H_{k|ij}=G_k.
\label{eq:appendix-source-11}
\end{equation}
For any pair \(0\le H\le E_\lambda=K_\lambda^*K_\lambda\), the operator
Radon--Nikodym lemma gives an effect \(0\le N\le I_2\) on the branch output such
that
\[
 H=K_\lambda^*NK_\lambda.
\]
Hence \eqref{eq:appendix-source-10}--\eqref{eq:appendix-source-11} realize every fixed measurement
\(\{G_k,I-G_k\}\).

It remains to reproduce \(B_{1+\delta}\).  At \(\delta=0\), choose
\[
 H_{B|0}^{(0)}=0,
 \qquad
 H_{B|ij}^{(0)}=\frac12E_{ij}.
\]
Then
\begin{equation}
\sum_{i<j}H_{B|ij}^{(0)}
 =
 \frac12(I-G_0)
 =B_1.
\label{eq:appendix-source-12}
\end{equation}
We now show that the rank two branches provide all first order Hermitian
directions. Recall that $M_d^{\rm sa}$ denotes the real space of Hermitian
$d\times d$ matrices and that $\operatorname{Herm}(S)$ consists of the
Hermitian operators supported on $S$. The sums of these spaces below are
real linear sums. Write
\[
 G_i=|v_i\rangle\langle v_i|
\]
with the normalization absorbed into \(v_i\), and let
\begin{equation}
\mathcal W
 =
 \sum_{1\le i<j\le N}
 \operatorname{Herm}\bigl(\operatorname{span}\{v_i,v_j\}\bigr)
 \subseteq M_d^{\rm sa}.
\label{eq:appendix-source-13}
\end{equation}
Let \(F_0\) be the Hermitian dual MIC operator,
\[
 \operatorname{Tr}(F_0G_i)=\delta_{0i}.
\]
We use the trace pairing to define
\[
 F_0^\perp:=\{H\in M_d^{\rm sa}:\operatorname{Tr}(F_0H)=0\}.
\]
Since every \(G_i\), \(i\ge1\), belongs to \(\mathcal W\), linear independence
of the MIC gives
\begin{equation}
F_0^\perp
 =
 \operatorname{span}_{\mathbb R}\{G_i:i\ge1\}
 \subseteq\mathcal W.
\label{eq:appendix-source-14}
\end{equation}
The left hand side has real codimension one.  Therefore either
\(\mathcal W=F_0^\perp\) or \(\mathcal W=M_d^{\rm sa}\).

Assume for contradiction that \(\mathcal W=F_0^\perp\).  Since the complete
Hermitian operator space on every pair span belongs to \(\mathcal W\), we obtain
\begin{equation}
\langle v_i,F_0v_j\rangle=0
 \qquad
 \forall i,j\ge1.
\label{eq:appendix-source-15}
\end{equation}
The vectors \(\{v_i:i\ge1\}\) span \(\mathbb C^d\).  Indeed, if a nonzero
\(u\) were orthogonal to all of them, then
\[
 (I-G_0)u=0,
\]
so \(G_0u=u\).  Since \(G_0\) has rank one, this would make \(G_0\) a rank one
projection, contrary to the MIC construction.  Thus \eqref{eq:appendix-source-15} forces \(F_0=0\),
contradicting \(\operatorname{Tr}(F_0G_0)=1\).  Hence
\begin{equation}
\mathcal W=M_d^{\rm sa}.
\label{eq:appendix-source-16}
\end{equation}

In particular there exist Hermitian operators
\[
 X_{ij}\in
 \operatorname{Herm}\bigl(\operatorname{span}\{v_i,v_j\}\bigr)
\]
such that
\begin{equation}
\sum_{i<j}X_{ij}=-\frac12G_0.
\label{eq:appendix-source-17}
\end{equation}
No two MIC effects are proportional, so each \(E_{ij}\) is strictly positive on its
two-dimensional support.  Hence there is a finite constant
\begin{equation}
C
 =
 \max_{i<j}
 \left\|
 E_{ij}^{-1/2}X_{ij}E_{ij}^{-1/2}
 \right\|_\infty,
\label{eq:appendix-source-18}
\end{equation}
where inverses are taken on the support.  Choose \(\varepsilon>0\) so that
\[
 \varepsilon C<\frac12,
 \qquad 1+\varepsilon<\lambda_{\max}(G_0)^{-1}.
\]
Here \(\lambda_{\max}(G_0)\) denotes the largest eigenvalue of \(G_0\).
The second condition explicitly keeps \(B_{1+\delta}\) inside the effect interval.
For \(0\le\delta<\varepsilon\), define
\begin{equation}
H_{B|ij}^{(\delta)}
 =
 \frac12E_{ij}+\delta X_{ij},
 \qquad
 H_{B|0}^{(\delta)}=0.
\label{eq:appendix-source-19}
\end{equation}
Equation \eqref{eq:appendix-source-18} implies
\[
 0\le H_{B|ij}^{(\delta)}\le E_{ij}.
\]
Using \eqref{eq:appendix-source-12} and \eqref{eq:appendix-source-17},
\begin{equation}
\sum_{i<j}H_{B|ij}^{(\delta)}
 =
 B_1-\frac\delta2G_0
 =
 \frac{I-(1+\delta)G_0}{2}
 =B_{1+\delta}.
\label{eq:appendix-source-20}
\end{equation}
Thus \(B_{1+\delta}\) and its complement are realized by the same rank-two
preprocessing instrument.  Together with \eqref{eq:appendix-source-10}--\eqref{eq:appendix-source-11}, this proves
2-simulability of the entire family.
\end{proof}

\begin{proof}[Proof of the $(d,2)$ corner in Theorem~\ref{thm:maximal-boundary}]
For the MIC family \(\mathcal M_{1+\delta}\), the Zhang--Chen
proper subspace result provides \(\delta_1>0\) such that for all sufficiently small
\(0<\delta<\delta_1\), the family is incompatible on \(\mathbb C^d\) but compatible
after compression to every proper subspace.  Therefore
\[
 \overline R=d-1,
 \qquad
 D_{\rm act}=d.
\]
Lemma~\ref{lem:mic-simulation} provides \(\delta_2>0\) such that the same family is
2-simulable for \(0<\delta<\delta_2\).  Choose
\[
 0<\delta<\min\{\delta_1,\delta_2\}.
\]
Then \(D_{\rm sim}\le2\).  Since the family is incompatible, it is not
1-simulable, so
\[
 D_{\rm sim}=2.
\]
Finally the simulability--preparability equivalence gives
\[
 D_{\rm prep}=2.
\]
\end{proof}

\begin{proposition}[]
Assume at least one summand is incompatible. For the statement involving
$D_{\rm act}$ assign $D_{\rm act}=+\infty$ to a compatible family. Then
\[
 D_{\rm act}(\mathcal M\oplus\mathcal N)
 =
 \min\{D_{\rm act}(\mathcal M),D_{\rm act}(\mathcal N)\},
\]
whereas
\[
 D_{\rm sim}(\mathcal M\oplus\mathcal N)
 =
 \max\{D_{\rm sim}(\mathcal M),D_{\rm sim}(\mathcal N)\}.
\]
The same maximum formula holds for the preparation dimension of the associated
canonical assemblages.
\end{proposition}

\begin{proof}
For $D_{\rm act}$, the upper bound follows by supporting a steering state
inside any incompatible summand.  Conversely, let
\[
 k<\min\{D_{\rm act}(\mathcal M),D_{\rm act}(\mathcal N)\}
\]
and let $V:\mathbb C^k\to\mathcal H_1\oplus\mathcal H_2$ be an isometry. Write
\[
 V_j=P_jV,\qquad R_j=(V_j^*V_j)^{1/2},
\]
so $R_1^2+R_2^2=I_k$, and take polar decompositions $V_j=U_jR_j$.
Each initial space of $U_j$ has dimension at most $k$.  If the summand is
compatible, its compression is compatible.  Otherwise $k<D_{\rm act}(\mathcal M_j)$,
so its compression is again compatible. If $G_\omega^{(j)}$ is a
parent on that support, then
\[
 R_jG_\omega^{(j)}R_j
\]
is a subnormalized parent of total mass $R_j^2$. The disjoint union of the two
parent outcome sets has total mass $I_k$ and is a parent for
$V^*(\mathcal M\oplus\mathcal N)V$. Thus every $k$-dimensional compression is
compatible.

For $D_{\rm sim}$, if the two families are $r_1$- and $r_2$-simulable, embed
their simulator spaces into dimension $r=\max\{r_1,r_2\}$ and take the union of
the two simulation instruments, each supported on its own direct summand. This gives
an $r$-simulation of the direct sum. Conversely, restricting any $r$-simulation
of the direct sum to either summand replaces the Kraus operators by $K_\lambda P_j$,
which still have rank at most $r$. Hence each summand is itself $r$-simulable.
\end{proof}

\begin{proof}[Proof of the boundary claim in Theorem~\ref{thm:maximal-boundary}]
Fix \(s\in\{2,\ldots,d\}\). Use the projective family
\eqref{eq:sharp-example} on \(\mathbb C^s\), for which
Proposition~\ref{prop:sharp} and Appendix~\ref{app:pvm} give
\((D_{\rm act},D_{\rm prep})=(2,s)\).
Extend each binary measurement to
\(\mathbb C^d=\mathbb C^s\oplus\mathbb C^{d-s}\) by the same compatible deterministic
binary block.  The direct sum proposition preserves the pair \((2,s)\).

Fix now \(r\in\{2,\ldots,d\}\).  In dimension \(r\), take a sufficiently small
Zhang--Chen MIC perturbation from the proof of the $(d,2)$ corner above.  It is a family of \(r^2\)
binary measurements and satisfies
\[
 (D_{\rm act},D_{\rm prep})=(r,2).
\]
Extend all binary measurements by a common compatible scalar block on
\(\mathbb C^{d-r}\).  The direct sum proposition again preserves the pair, giving
\((r,2)\) on \(\mathbb C^d\).
\end{proof}

\section{Robustness of maximal separations}\label{app:robust}
We establish Theorem~\ref{thm:robust} for the operator norm topology
\eqref{eq:robust-topology}, with the number $m$ of binary settings fixed.
Write $\mathsf{JM}_{d,m}\subset\mathfrak B_{d,m}$ for the jointly measurable
families and $\mathsf{Sim}_{r;d,m}\subset\mathfrak B_{d,m}$ for the families
simulable by a common preprocessing instrument with quantum output
dimension at most $r$.

\begin{lemma}[Compactness of compatibility and simulation sets]
\label{lem:robust-closed}
For fixed $d,m$ and $1\le r\le d$, both
$\mathsf{JM}_{d,m}$ and $\mathsf{Sim}_{r;d,m}$ are compact.
\end{lemma}
\begin{proof}
A binary jointly measurable family admits a parent POVM
$\{H_{\varepsilon}\}_{\varepsilon\in\{\pm1\}^m}$ with
$H_{\varepsilon}\ge0$, $\sum_{\varepsilon}H_{\varepsilon}=I_d$, and
$E_x=\sum_{\varepsilon:\varepsilon_x=+1}H_{\varepsilon}$.
The parent POVM set is compact and its marginal map is continuous, 
therefore $\mathsf{JM}_{d,m}$ is compact.

For simulation, consider the compact set
\begin{equation}
 \mathcal C_r=\left\{(A,X_1,\ldots,X_m):
 A\ge0,\ \Tr A=1,\ \operatorname{rank}A\le r,\
 0\le X_x\le A\ \text{for all }x\right\}.
 \label{eq:robust-Cr}
\end{equation}
We claim that $\mathcal E=(E_1,\ldots,E_m)$ is $r$-simulable precisely when
\begin{equation}
 \left(\frac{I_d}{d},\frac{E_1}{d},\ldots,\frac{E_m}{d}\right)
 \in\operatorname{conv}(\mathcal C_r).
 \label{eq:robust-convhull}
\end{equation}
To see the forward implication, write the simulation in branches as
$E_x=\sum_\lambda K_\lambda^\dagger N_{x,\lambda}K_\lambda$,
where $\sum_\lambda K_\lambda^\dagger K_\lambda=I_d$ and
$\operatorname{rank}K_\lambda\le r$.
The branch operators $A_\lambda=K_\lambda^\dagger K_\lambda$ and
$X_{x,\lambda}=K_\lambda^\dagger N_{x,\lambda}K_\lambda$ satisfy
$0\le X_{x,\lambda}\le A_\lambda$.
After discarding zero branches and normalizing by $\Tr A_\lambda$, they
give \eqref{eq:robust-convhull} with weights $\Tr A_\lambda/d$.

Conversely, a convex decomposition in \eqref{eq:robust-convhull}
yields finitely many positive operators $A_\lambda,X_{x,\lambda}$
with $\sum_\lambda A_\lambda=I_d$,
$\sum_\lambda X_{x,\lambda}=E_x$,
$0\le X_{x,\lambda}\le A_\lambda$, and
$\operatorname{rank}A_\lambda\le r$.
Let $K_\lambda=A_\lambda^{1/2}$, viewed as a map into
$\operatorname{supp}A_\lambda$, and take
$N_{x,\lambda}=A_\lambda^{-1/2}X_{x,\lambda}A_\lambda^{-1/2}$
on this support (using the inverse restricted to the support).
Then $0\le N_{x,\lambda}\le I$ and
$X_{x,\lambda}=K_\lambda^\dagger N_{x,\lambda}K_\lambda$.
This realizes an $r$-dimensional simulation.
Since the convex hull of a compact set is compact in finite dimension,
\eqref{eq:robust-convhull} proves the claim.
\end{proof}

\begin{lemma}[]
\label{lem:robust-ball}
If $\mathcal E=(E_1,\ldots,E_m)\in\mathfrak B_{d,m}$ satisfies
\begin{equation}
 \max_x\|E_x-I_d/2\|_\infty<\frac{1}{2m},
 \label{eq:robust-JMball}
\end{equation}
then $\mathcal E$ is jointly measurable.
\end{lemma}
\begin{proof}
Put $\Delta_x=E_x-I_d/2$.  For every
$\varepsilon\in\{\pm1\}^m$, set
\begin{equation}
 H_\varepsilon=2^{-m}\left(I_d+2\sum_{x=1}^m
                  \varepsilon_x\Delta_x\right).
 \label{eq:robust-parent}
\end{equation}
The norm bound implies $H_\varepsilon\ge0$ for every sign string.
Summing these operators gives $I_d$, and the marginal obtained by
summing over $\varepsilon_x=+1$ equals $E_x$. Thus they form a
parent POVM.
\end{proof}

\begin{proof}[Proof of Theorem~\ref{thm:robust}]
\emph{The pair $(2,d)$.}
Let $\mathcal P_d\in\mathfrak B_{d,d+1}$ be the projective
family of Eq.~\eqref{eq:sharp-example}.
For the fixed isometry $V:\mathbb C^2\to\mathbb C^d$ with range
$\operatorname{span}\{|0\rangle,|1\rangle\}$, the compressed
$P_0$ is sharp and does not commute with the compressed $Q$,
hence $V^\dagger\mathcal P_dV$ is incompatible.
The compactness of $\mathsf{JM}_{2,d+1}$ yields a strictly positive
distance from this compressed family to the compatible set.
Likewise, $D_{\rm sim}(\mathcal P_d)=d$ by
Proposition~\ref{prop:sharp}, so $\mathcal P_d$ has positive
distance from the compact set $\mathsf{Sim}_{d-1;d,d+1}$.
Every sufficiently small perturbation of $\mathcal P_d$ inside
$\mathfrak B_{d,d+1}$ retains an incompatible two dimensional
compression and remains outside $\mathsf{Sim}_{d-1;d,d+1}$.
Therefore $D_{\rm act}=2$ and $D_{\rm sim}=D_{\rm prep}=d$
on a nonempty relative open neighborhood, denoted $\mathcal U_-$.

\emph{The pair $(d,2)$.}
Choose the MIC family $\mathcal M=\mathcal M_{1+\delta}$ from
Section~\ref{sec:maximal}, for a positive $\delta$ small enough that
$\mathcal M$ is globally incompatible, every proper isometric
compression is jointly measurable, and $D_{\rm sim}(\mathcal M)=2$.
Put $m=d^2$ and $\mathcal T=(I_d/2,\ldots,I_d/2)$.
By compactness of $\mathsf{JM}_{d,m}$ and incompatibility of
$\mathcal M$, we can choose $0<\eta<1$ sufficiently close to one
such that $\mathcal M^{(\eta)}=\eta\mathcal M+(1-\eta)\mathcal T$
is still incompatible.  In particular,
$\Delta_{\rm inc}:=\operatorname{dist}(\mathcal M^{(\eta)},
\mathsf{JM}_{d,m})>0$.

Choose any radius
\begin{equation}
 0<\rho<\min\!\left\{\Delta_{\rm inc},\frac{1-\eta}{2m}\right\}
 \label{eq:robust-positive-radius}
\end{equation}
and let $\mathcal N\in\mathfrak B_{d,m}$ satisfy
$\|\mathcal N-\mathcal M^{(\eta)}\|_{\max}<\rho$.
Then, entry by entry,
\begin{equation}
 \mathcal E=\frac{\mathcal N-\eta\mathcal M}{1-\eta}
 =\mathcal T+\frac{\mathcal N-\mathcal M^{(\eta)}}{1-\eta}
 \label{eq:robust-noise-E}
\end{equation}
obeys the hypothesis of Lemma~\ref{lem:robust-ball}.
Hence $\mathcal E$ is a binary jointly measurable family, and
$\mathcal N=\eta\mathcal M+(1-\eta)\mathcal E$.
Since joint measurability is preserved by compression and convex
mixtures, all proper compressions of $\mathcal N$ are compatible.
Also, $\mathcal E$ is $1$-simulable and $\mathcal M$ is $2$-simulable and
convex mixing of their preprocessing instruments makes
$\mathcal N$ $2$-simulable.
Finally, the bound $\rho<\Delta_{\rm inc}$ ensures that
$\mathcal N$ remains globally incompatible.
Equation~\eqref{eq:activation} now gives $D_{\rm act}(\mathcal N)=d$,
while incompatibility and $2$-simulability imply
$D_{\rm prep}(\sigma^{\mathcal N})=D_{\rm sim}(\mathcal N)=2$.
The indicated ball is a nonempty relatively open set $\mathcal U_+$.
\end{proof}
\section{Clifford compatibility thresholds and witnesses}\label{app:clifford}

We give the finite level threshold argument and the exact witness bounds used
in Section~\ref{sec:interior}. The matrix diamond is defined in
Eq.~\eqref{eq:clifford-diamond}, and its Clifford norm in
Eq.~\eqref{eq:clifford-constant}. For the operator system formulation, let
$V_g$ be the function system spanned by the constant function $e_0$ and
coordinate functions $e_1,\ldots,e_g$ on the discrete cube
$\{\pm1\}^g$. We write $\OMIN(V_g)$ for its minimal operator system
structure and define the unital linear map
\[
 \beta_t:\OMIN(V_g)\longrightarrow M_d,\qquad
 \beta_t(e_0)=I_d,\quad \beta_t(e_i)=t\Gamma_i^T.
\]
For $k\le d$, the map $\beta_t$ is $k$-positive precisely when every
$k$-dimensional compression of the Clifford POVM family is jointly
measurable. This is the standard matrix diamond correspondence
\cite{BluhmNechita2018}.
The parameter $t_k(g)$ is the corresponding maximal visibility.

\begin{proposition}[Finite level threshold as a matrix diamond norm]
For every \(k\le d\),
\[
 t_k(g)=\frac1{C_{g,k}}.
\]
\end{proposition}

\begin{proof}
An arbitrary self adjoint element of \(M_k(\OMIN(V_g))\) has the form
\[
 A_0\otimes e_0+\sum_{i=1}^gA_i\otimes e_i.
\]
Assume first that \(A_0>0\).  Congruence by \(A_0^{-1/2}\) reduces positivity to
\[
 I_k\otimes e_0+\sum_iX_i\otimes e_i\ge0,
 \qquad
 X_i=A_0^{-1/2}A_iA_0^{-1/2}.
\]
Using the commutative cube realization of \(\OMIN(V_g)\), this is equivalent to
\[
 I_k+\sum_i\varepsilon_iX_i\ge0
 \quad\forall\varepsilon\in\{\pm1\}^g,
\]
i.e. \(X\in\mathcal D_{\diamond,g}(k)\).

The \(k\)-th amplification of \(\beta_t\) maps this normalized element to
\[
 I_k\otimes I_d
 +
 t\sum_iX_i\otimes\Gamma_i^T.
\]
Because \(X\in\mathcal D_{\diamond,g}(k)\) implies \(-X\in\mathcal D_{\diamond,g}(k)\),
positivity for all \(X\) is equivalent to
\[
 t\left\|
 \sum_iX_i\otimes\Gamma_i^T
 \right\|_\infty\le1
 \qquad\forall X\in\mathcal D_{\diamond,g}(k).
\]
Thus
\[
 t\le\frac1{C_{g,k}}.
\]
The case \(A_0\ge0\) follows by replacing \(A_0\) by \(A_0+\epsilon I_k\) and letting
\(\epsilon\downarrow0\).  Hence the largest admissible \(t\) is \(1/C_{g,k}\).
\end{proof}

\begin{proof}[Proof of $C_{g,2}=\sqrt3$ in Theorem~\ref{thm:clifford-threshold}]
We first establish the upper bound $C_{g,2}\le\sqrt3$.
Let
\[
 X=(X_1,\ldots,X_g)\in\mathcal D_{\diamond,g}(2).
\]
For every sign vector \(\varepsilon\), put
\[
 S_\varepsilon:=\sum_i\varepsilon_iX_i.
\]
Then \(S_\varepsilon\) is a Hermitian contraction, hence
\[
 S_\varepsilon^2\le I_2.
\]
Averaging over all \(2^g\) sign vectors eliminates the mixed terms:
\begin{equation}\label{eq:clifford-src-34}
\frac1{2^g}\sum_\varepsilon S_\varepsilon^2
 =
 \sum_{i=1}^gX_i^2
 \le I_2.
\end{equation}

Write every Hermitian \(2\times2\) matrix in Pauli form
\[
 X_i=a_iI_2+v_i\cdot\sigma,
 \qquad
 a_i\in\mathbb R,\quad v_i\in\mathbb R^3.
\]
Taking the trace in \eqref{eq:clifford-src-34} gives
\[
 \sum_i\bigl(a_i^2+\|v_i\|_2^2\bigr)\le1.
\]
In particular,
\begin{equation}\label{eq:clifford-src-35}
q^2:=\sum_i\|v_i\|_2^2\le1.
\end{equation}

Consider
\[
 Z:=\sum_iX_i\otimes\Gamma_i^T.
\]
Using the Clifford relations,
\begin{equation}\label{eq:clifford-src-36}
Z^2
 =
 \sum_iX_i^2\otimes I_d
 +
 \sum_{i<j}[X_i,X_j]\otimes\Gamma_i^T\Gamma_j^T.
\end{equation}
For Pauli matrices,
\begin{equation}\label{eq:clifford-src-37}
[X_i,X_j]
 =
 2i\,(v_i\times v_j)\cdot\sigma.
\end{equation}

Let \(B\in M_{3,g}(\mathbb R)\) be the matrix whose \(i\)-th column is \(v_i\), and
let
\[
 s_1,\ldots,s_r
\]
be its nonzero singular values, where
\[
 r=\operatorname{rank}B\le3.
\]
Choose an orthogonal matrix $O\in O(g)$ from a singular value
decomposition $B=U\Sigma O^T$. Set
\[
 \widetilde X_p=\sum_{i=1}^gO_{ip}X_i,
 \qquad
 \widetilde\Gamma_p=\sum_{i=1}^gO_{ip}\Gamma_i^T.
\]
The operators $\widetilde\Gamma_p$ are again self adjoint unitaries
satisfying the Clifford anticommutation relations. Orthogonality of $O$
gives $Z=\sum_p\widetilde X_p\otimes\widetilde\Gamma_p$ and
$\sum_p\widetilde X_p^2=\sum_iX_i^2$.
The vectors multiplying the Pauli matrices in $\widetilde X_p$ are the
columns of $BO=U\Sigma$. They are $s_pu_p$ for $p\le r$, with
orthonormal vectors $u_1,\ldots,u_r\in\mathbb R^3$, and vanish for
$p>r$. The scalar parts commute, so
$\|[\widetilde X_p,\widetilde X_q]\|=2s_ps_q$ for $p<q\le r$.
Applying the expansion \eqref{eq:clifford-src-36} to the transformed
tuple shows that the commutator term is unchanged. Hence
\[
 \left\|
 \sum_{i<j}[X_i,X_j]\otimes\Gamma_i^T\Gamma_j^T
 \right\|
 \le
 2\sum_{p<q}s_ps_q.
\]
By Cauchy--Schwarz,
\begin{equation}\label{eq:clifford-src-38}
2\sum_{p<q}s_ps_q
 =
 \left(\sum_ps_p\right)^2-\sum_ps_p^2
 \le
 (r-1)\sum_ps_p^2
 =
 (r-1)q^2.
\end{equation}

If \(r=0\), then the commutator term vanishes and \eqref{eq:clifford-src-34} immediately gives
\(\|Z\|\le1\le\sqrt3\).
Assume \(r\ge1\). Combining \eqref{eq:clifford-src-34}, \eqref{eq:clifford-src-36}, \eqref{eq:clifford-src-38}, and \(q^2\le1\),
\[
 \|Z\|^2
 =
 \|Z^2\|
 \le
 1+(r-1)q^2
 \le r
 \le 3.
\]
Thus
\begin{equation}\label{eq:clifford-src-39}
C_{g,2}\le\sqrt3.
\end{equation}

For the matching lower bound, choose three anticommuting Hermitian unitaries
\[
 F_1,F_2,F_3\in M_2
\]
(take the three Pauli matrices), and set
\[
 X_i=\frac1{\sqrt3}F_i
 \quad (i\le 3),
 \qquad
 X_i=0
 \quad(i>3).
\]
For every sign vector,
\[
 \left(\sum_{i=1}^{3}\varepsilon_iX_i\right)^2
 =
 \frac1{3}\sum_{i=1}^{3}I_2
 =
 I_2,
\]
so \(X\in\mathcal D_{\diamond,g}(2)\).

The target Clifford representation restricted to the first three
generators contains a two dimensional irreducible block.  Choose the \(F_i\)'s as the
conjugate representation of such a block.  On the corresponding maximally entangled
vector \(\Omega\),
\[
 (F_i\otimes\Gamma_i^T)\Omega=\Omega
 \qquad(i=1,\ldots,3)
\]
(after the harmless choice of signs/basis in the irreducible block). Therefore
\[
 \left\|
 \sum_iX_i\otimes\Gamma_i^T
 \right\|
 \ge
 \frac{3}{\sqrt3}
 =
 \sqrt3.
\]
Together with \eqref{eq:clifford-src-39},
\[
 C_{g,2}=\sqrt3.
\]
The threshold formula follows from the preceding proposition.
\end{proof}

\begin{proof}[Proof of $C_{g,3}>\sqrt3$ in Theorem~\ref{thm:clifford-threshold}]
It is enough to prove the claim for five generators.  For \(g>5\), the same point of the
matrix diamond is embedded by setting
\[
 X_6=\cdots=X_g=0.
\]

We work first with the standard irreducible five generator Clifford representation in
\(M_4\):
\begin{equation}\label{eq:clifford-src-40}
\begin{aligned}
 \Gamma_1&=\sigma_x\otimes I_2,
&
 \Gamma_2&=\sigma_y\otimes I_2,
\\
 \Gamma_3&=\sigma_z\otimes\sigma_x,
&
 \Gamma_4&=\sigma_z\otimes\sigma_y,
\\
 \Gamma_5&=\sigma_z\otimes\sigma_z.
\end{aligned}
\end{equation}
Any representation of five Clifford generators contains an irreducible four dimensional
block of one of the two odd Clifford types. The two types differ only by a sign change of
one generator, which can be absorbed into the corresponding \(X_i\).

Define the exact rational parameters
\begin{equation}\label{eq:clifford-src-41}
\begin{gathered}
 \lambda=\frac{9999999}{10000000},
 \qquad
 z=\frac{5363711}{10000000},
 \qquad
 a=\frac{1464813}{10000000},
\\
 p=\frac{72471}{10000000},
 \qquad
 q=\frac{7253809}{10000000},
 \qquad
 r=-\frac{7981512}{10000000},
 \qquad
 c=\frac{7915042}{10000000}.
\end{gathered}
\end{equation}

Introduce the Hermitian \(3\times3\) matrices
\begin{equation}\label{eq:clifford-src-42}
A=
 \begin{pmatrix}
 -z&0&0\\
 0&0&0\\
 0&0&z
 \end{pmatrix},
\quad
 D=
 \begin{pmatrix}
 0&a&0\\
 a&0&a\\
 0&a&0
 \end{pmatrix},
\quad
 E=
 \begin{pmatrix}
 0&ia&0\\
 -ia&0&-ia\\
 0&ia&0
 \end{pmatrix},
\end{equation}
and
\begin{equation}\label{eq:clifford-src-43}
B=
 \begin{pmatrix}
 p&0&r\\
 0&q&0\\
 r&0&p
 \end{pmatrix},
\qquad
 C=
 \begin{pmatrix}
 0&0&ic\\
 0&0&0\\
 -ic&0&0
 \end{pmatrix}.
\end{equation}
Now set
\begin{equation}\label{eq:clifford-src-44}
X_1=\lambda A,\qquad
 X_2=\lambda D,\qquad
 X_3=\lambda E,
\end{equation}
and
\begin{equation}\label{eq:clifford-src-45}
X_4=\frac{\lambda}{2}(B+C),
 \qquad
 X_5=\frac{\lambda}{2}(C-B).
\end{equation}

We first verify that
\[
 X=(X_1,\ldots,X_5)\in\mathcal D_{\diamond,5}(3).
\]

\medskip\noindent
\textit{Case 1: the last two signs are equal.}
If \(\varepsilon_4=\varepsilon_5\), then
\[
 \varepsilon_4X_4+\varepsilon_5X_5
 =
 \lambda\varepsilon_4 C.
\]
For arbitrary \(\varepsilon_1,\varepsilon_2,\varepsilon_3,\varepsilon_4\in\{\pm1\}\),
a direct determinant computation gives
\begin{equation}\label{eq:clifford-src-46}
\chi_{\varepsilon_1 A+\varepsilon_2D+\varepsilon_3E+\varepsilon_4C}(\mu)
 =
 \mu\Bigl(
 \mu^2-(z^2+4a^2+c^2)
 \Bigr).
\end{equation}
Hence the corresponding signed sum has norm
\[
 \lambda\sqrt{z^2+4a^2+c^2}.
\]
Exact rational arithmetic yields the strict bound
\begin{equation}\label{eq:clifford-src-47}
1-\lambda^2(z^2+4a^2+c^2)
 >2.59\times10^{-7}>0.
\end{equation}
Thus every signed sum in this case is a strict contraction.

\medskip\noindent
\textit{Case 2: the last two signs are opposite.}
If \(\varepsilon_4=-\varepsilon_5\), then the last two terms reduce, up to an overall
sign, to \(\lambda B\).
Moreover, the characteristic polynomial of
\[
 \varepsilon_1A+\varepsilon_2D+\varepsilon_3E+B
\]
is independent of
\(\varepsilon_1,\varepsilon_2,\varepsilon_3\):
\begin{equation}\label{eq:clifford-src-48}
\begin{aligned}
 \chi(\mu)
 &=
 \mu^3-(2p+q)\mu^2
 \\
 &\quad+
 \bigl(
 p^2+2pq-r^2-z^2-4a^2
 \bigr)\mu
 \\
 &\quad+
 4a^2p-4a^2r-p^2q+qr^2+qz^2.
\end{aligned}
\end{equation}
Consequently all these signed sums have the same spectrum, changing \(B\) to \(-B\)
only changes the spectrum by an overall sign.

It therefore suffices to check the representative
\[
 S:=\lambda(A+D+E+B).
\]
By Sylvester's criterion, \(I_3\pm S>0\).  Indeed, exact rational evaluation of the
leading principal minors gives the following positive lower bounds:
\begin{equation}\label{eq:clifford-src-49}
\begin{array}{c|ccc}
 & \Delta_1 & \Delta_2 & \Delta_3\\ \hline
 I_3+S
 &
 >0.4708
 &
 >0.7695
 &
 >2.9\times10^{-7}
\\
 I_3-S
 &
 >1.5291
 &
 >0.3770
 &
 >2.1\times10^{-8}.
\end{array}
\end{equation}
Thus every signed sum in the second case is also a contraction.  Hence
\[
 X\in\mathcal D_{\diamond,5}(3).
\]

We now show that this feasible point violates the putative \(\sqrt3\) bound.  Define
\begin{equation}\label{eq:clifford-src-50}
Z:=\sum_{j=1}^5X_j\otimes\Gamma_j^T.
\end{equation}
In the standard product basis of \(\mathbb C^3\otimes\mathbb C^4\), consider the
vector with Gaussian integer entries
\begin{equation}\label{eq:clifford-src-51}
\begin{aligned}
 w={}&(
 -35036,\,
 -33564-1413i,\,
 33564+1413i,\,
 35036,
\\
&-6049+2361i,\,
 5700+14604i,\,
 5700+14604i,\,
 -6049+2361i,
\\
&-25773+23733i,\,
 23733-23775i,\,
 -23733+23775i,\,
 25773-23733i
 )^T .
\end{aligned}
\end{equation}
Exact rational evaluation of the Rayleigh quotient gives
\begin{equation}\label{eq:clifford-src-52}
\frac{w^*Zw}{w^*w}
 >\frac{17327}{10000}>\sqrt3,
 \qquad
 \left(\frac{17327}{10000}\right)^2-3
 =\frac{224929}{10^8}>0.
\end{equation}
Therefore
\[
 \|Z\|_\infty>\sqrt3,
\]
and hence
\[
 C_{5,3}>\sqrt3.
\]
Embedding the same five matrices and setting the remaining \(X_i\)'s equal to zero gives
\[
 C_{g,3}>\sqrt3
 \qquad(g\ge5).
\]

Finally, the exact second-level theorem gives
\[
 C_{g,2}=\sqrt3
 \qquad(g\ge3),
\]
so
\[
 t_3(g)=\frac1{C_{g,3}}
 <
 \frac1{\sqrt3}
 =
 t_2(g)
 \qquad(g\ge5).
\]
At
\[
 t=\frac1{\sqrt3},
\]
the map is therefore \(2\)-positive but not \(3\)-positive.
\end{proof}

Let \(\Gamma_1,\ldots,\Gamma_g\) be pairwise anticommuting self-adjoint unitaries.
For a dichotomic assemblage \(\sigma=\{\sigma_{\pm|i}\}_{i=1}^g\), define
\[
F_g(\sigma)
=
\sum_{i=1}^g
\Tr\!\left[
\Gamma_i^T(\sigma_{+|i}-\sigma_{-|i})
\right].
\]
For the canonical noisy Clifford assemblage
\[
M_{\pm|i}^{(t)}=\frac12(I\pm t\Gamma_i),
\qquad
\sigma_{\pm|i}^{(t)}
=
\frac1{2d}(I\pm t\Gamma_i^T),
\]
one has
\[
F_g(\sigma^{(t)})=gt.
\]

\begin{proof}[Proof of Proposition~\ref{prop:clifford-witness}]
By convexity it is enough to consider an assemblage generated from a normalized pure
state \(|\psi\rangle\) of Schmidt rank \(s\le r\).  Let \(P\) denote the projection
onto the Schmidt support of Alice.  If
\[
 A_i=M_{+|i}-M_{-|i},
 \qquad \|A_i\|\le1,
\]
then only the compression
\[
 \widetilde A_i=PA_iP
\]
contributes to the expectation value on \(|\psi\rangle\).  Thus
\[
 F_g(\sigma)
 =
 \sum_{i=1}^g
 \langle\psi|
   \widetilde A_i\otimes\Gamma_i^T
 |\psi\rangle.
\]

Regard the bipartite Hilbert space as a real Hilbert space with scalar product
\[
 (x,y)_{\mathbb R}=\operatorname{Re}\langle x,y\rangle.
\]
Set
\[
 u_i=(\widetilde A_i\otimes I)|\psi\rangle,
 \qquad
 v_i=(I\otimes\Gamma_i^T)|\psi\rangle.
\]
Then \(\|u_i\|\le1\).  Moreover,
\[
 (v_i,v_j)_{\mathbb R}=\delta_{ij}.
\]
Indeed, \(\|v_i\|=1\), whereas for \(i\ne j\) the operator
\(\Gamma_i^T\Gamma_j^T\) is anti-Hermitian, so its expectation value has zero real
part.

All vectors \(u_i\) belong to the real subspace
\[
 U_\psi
 =
 \left\{
   (A\otimes I)|\psi\rangle:
   A=A^\dagger,\ A=PAP
 \right\}.
\]
Because \(P\mathcal H_A\) has dimension \(s\),
\[
 \dim_{\mathbb R}U_\psi\le s^2\le r^2.
\]
Let \(Q_\psi\) be the real orthogonal projection onto \(U_\psi\).  Then
\[
\begin{aligned}
 |F_g(\sigma)|
 &\le
 \sum_{i=1}^g |(u_i,v_i)_{\mathbb R}|
\\
 &=
 \sum_{i=1}^g |(u_i,Q_\psi v_i)_{\mathbb R}|
\\
 &\le
 \sum_{i=1}^g \|Q_\psi v_i\|
\\
 &\le
 \sqrt{
   g\sum_{i=1}^g\|Q_\psi v_i\|^2
 }.
\end{aligned}
\]
Since the \(v_i\) are orthonormal in the real Hilbert space, Bessel's inequality gives
\[
 \sum_{i=1}^g\|Q_\psi v_i\|^2
 \le
 \operatorname{rank}_{\mathbb R}Q_\psi
 =
 \dim_{\mathbb R}U_\psi
 \le s^2.
\]
Therefore
\[
 |F_g(\sigma)|\le s\sqrt g\le r\sqrt g.
\]
For a mixed state of Schmidt number at most \(r\), apply the pure state bound to each
term in a Schmidt number decomposition and use linearity of \(F_g\).

Finally, inserting \(F_g(\sigma^{(t)})=gt\) yields
\[
 gt\le r\sqrt g
\]
for every \(r\)-preparation, hence \(r\ge t\sqrt g\).
\end{proof}

\section{Explicit qutrit protocol}\label{app:optics}

We give an idealized qutrit implementation of the separation
\((D_{\rm act},D_{\rm prep})=(3,2)\). The globally incompressible MIC family
originates with Zhang and Chen~\cite{ZhangChen2026}.  The rank two simulation
and explicit optical prescription below complete the comparison.

Set $\omega=e^{2\pi i/3}$ and let
\[
\begin{aligned}
 u_0&=(0,1,-1)^T/\sqrt2,&
 u_1&=(0,1,-\omega)^T/\sqrt2,&
 u_2&=(0,1,-\omega^2)^T/\sqrt2,\\
 u_3&=(-1,0,1)^T/\sqrt2,&
 u_4&=(-\omega,0,1)^T/\sqrt2,&
 u_5&=(-\omega^2,0,1)^T/\sqrt2,\\
 u_6&=(1,-1,0)^T/\sqrt2,&
 u_7&=(1,-\omega,0)^T/\sqrt2,&
 u_8&=(1,-\omega^2,0)^T/\sqrt2.
\end{aligned}
\]
Writing $P_i=|u_i\rangle\langle u_i|$ and $G_i=P_i/3$, we have
$\sum_{i=0}^{8}G_i=I_3$ and
$\Tr(P_iP_j)=1/4$ for $i\ne j$.
Take the eight effects $G_i$ ($1\le i\le8$) and the ninth binary
positive effect
\[
 B_{5/4}=\frac{I_3-\tfrac54G_0}{2}
        =\frac12I_3-\frac5{24}P_0.
\]
For $1\le i\le8$ a binary projector test $\{P_i,I_3-P_i\}$ followed
by accepting the $P_i$ outcome with probability $1/3$ implements $G_i$.
For the ninth setting, measuring $\{P_0,I_3-P_0\}$ and accepting with
probabilities $7/24$ and $1/2$ conditional on the two outcomes implements
$B_{5/4}$.
Because the $u_i$ have only two nonzero components, path interferometry
followed by classical postprocessing gives a natural idealized optical
implementation of these binary tests.  In arrangement A, Alice and Bob
share $|\Phi_3\rangle=3^{-1/2}\sum_{j=0}^2|jj\rangle$.  The canonical
assemblage is $\sigma_{a|x}=M_{a|x}^T/3$.

The exact compatibility threshold for the full qutrit family follows from
the rank one MIC argument of Zhang and Chen~\cite{ZhangChen2026}.
Indeed, the Hermitian MIC duals are $F_i=4P_i-I_3$, in particular,
$F_0^{-1}=-I_3+\tfrac43P_0$ exists.  The fixed rank one effects
$G_1,\ldots,G_8$ and the added $B_{1+\delta}$ are jointly measurable
precisely when $\delta\le0$ (for the allowed effect range), by the
MIC coefficient criterion of that reference.

For completeness, we verify compatibility of \emph{every} rank two
compression in the explicit interval containing $\delta=1/4$.
Let $\Pi=I_3-|u\rangle\langle u|$ be a rank two projection with
$\|u\|=1$, and define
\[
H_u=\frac12\bigl(F_0^{-1}|u\rangle\langle u|
              +|u\rangle\langle u|F_0^{-1}\bigr),
\qquad c_i(u)=\Tr(F_iH_u).
\]
Since $\Pi H_u\Pi=0$ and $c_0(u)=1$, MIC duality yields
\[
\Pi G_0\Pi+\sum_{i=1}^8 c_i(u)\Pi G_i\Pi=0.
\]
For $i\ge1$, the Hermitian part of $F_iF_0^{-1}$ has eigenvalues
$1,-1+2/\sqrt3,-1-2/\sqrt3$.  Therefore
$|c_i(u)|\le1+2/\sqrt3$, uniformly over $u$.
For $0\le\delta\le 2\sqrt3-3$ the coefficients
\[
a_0=0,\qquad a_i=\frac12(1+\delta c_i(u))\in[0,1]
\quad (1\le i\le8)
\]
constitute valid classical postprocessing of the compressed MIC parent,
and
\[
\sum_{i=0}^8a_i\Pi G_i\Pi
=\Pi\frac{I_3-(1+\delta)G_0}{2}\Pi
=\Pi B_{1+\delta}\Pi.
\]
Thus all rank two compressions are compatible at $\delta=1/4$. 
Rank one compressions are trivially compatible.  Together with global
incompatibility, this establishes $D_{\rm act}=3$ for the \emph{specified}
Hesse SIC family, rather than merely for an unspecified MIC.

We now give an explicit preparation using states of Schmidt rank at most
two. The simulator has 29 branches.  Let $\Pi_{ij}$ project onto the
two dimensional span of $u_i$ and $u_j$, and define
\begin{equation}
 E_0=G_0,\qquad
 E_{ij}=\frac{G_i+G_j}{7}=\frac{P_i+P_j}{21},
 \quad 1\le i<j\le8.
 \label{eq:opt-branches}
\end{equation}
They obey $E_0+\sum_{i<j}E_{ij}=I_3$ and have ranks one and two,
respectively.  For the first eight settings their positive subeffects are
\[
 H_{i|0}=0,\qquad
 H_{i|jk}=\begin{cases}P_i/21,&i\in\{j,k\},\\0,&\text{otherwise}.
 \end{cases}
\]
For the ninth setting define
\[
 X_{ij}=\Pi_{ij}\left(\frac{I_3}{304}-\frac{5P_0}{228}\right)\Pi_{ij},
 \qquad H_{9|0}=0,\qquad H_{9|ij}=\frac12E_{ij}+\frac14X_{ij}.
\]
The exact SIC identities
\[
 \sum_{i<j}\Pi_{ij}=20I_3-4P_0,\qquad
 \sum_{i<j}\Pi_{ij}P_0\Pi_{ij}=3I_3+7P_0
\]
imply $\sum_{i<j}X_{ij}=-G_0/2$, hence the ninth effects sum to
$B_{5/4}$.  Moreover,
\[
 \|E_{ij}^{-1/2}X_{ij}E_{ij}^{-1/2}\|_\infty
 \le\frac{119}{152},
\]
where the inverse is restricted to the two-dimensional support.  Thus
$0\le H_{9|ij}\le E_{ij}$, with a strictly positive margin at the
specified perturbation $\delta=1/4$.  The formulas therefore define
valid qubit binary POVMs on every nontrivial branch.

The branch weights are
\begin{equation}
 p_0=\frac{\Tr E_0}{3}=\frac19,\qquad
 p_{ij}=\frac{\Tr E_{ij}}{3}=\frac2{63},\qquad
 p_0+\sum_{i<j}p_{ij}=1.
 \label{eq:opt-probs}
\end{equation}
Choosing $K_\lambda:\mathbb C^3\rightarrow\mathbb C^2$ with
$K_\lambda^\dagger K_\lambda=E_\lambda$, the normalized state
\[
 |\psi_\lambda\rangle=\frac{(K_\lambda\otimes I_3)|\Phi_3\rangle}{\sqrt{p_\lambda}}
\]
has Schmidt rank at most two.  Because every pair effect $E_{ij}$ has
nonzero eigenvalues $1/14$ and $1/42$, the corresponding normalized
state has squared Schmidt coefficients $3/4$ and $1/4$.
Consequently all 28 pair states are locally unitarily equivalent to
\[
 |\psi_2\rangle=\frac{\sqrt3}{2}|00\rangle+\frac12|11\rangle,
\]
and the remaining branch is a product state. In a photonic implementation,
the states must be prepared \emph{directly} from a source whose entanglement
has Schmidt rank at most two.  For each classical branch,
Alice performs the qubit effect $N_{a|x}^{(\lambda)}$ satisfying
$K_\lambda^\dagger N_{a|x}^{(\lambda)}K_\lambda=H_{a|x,\lambda}$.
With the branch label kept on Alice's side, Bob receives
\begin{equation}
 \sum_\lambda p_\lambda\Tr_{A'}\!\left[
 (N_{a|x}^{(\lambda)}\otimes I_3)
 |\psi_\lambda\rangle\langle\psi_\lambda|\right]
 =\frac13\sum_\lambda H_{a|x,\lambda}^T
 =\frac{M_{a|x}^T}{3}.
 \label{eq:opt-assem}
\end{equation}
This establishes exact coincidence of the ideal assemblages of the
Schmidt rank three and Schmidt number two preparations.



\bibliographystyle{quantum}
\bibliography{omin_omax}

@article{WisemanJonesDoherty2007,
  author = {Wiseman, H. M. and Jones, S. J. and Doherty, A. C.},
  title = {Steering, Entanglement, Nonlocality, and the {Einstein--Podolsky--Rosen} Paradox},
  journal = {Phys. Rev. Lett.}, volume = {98}, pages = {140402}, year = {2007},
  doi = {10.1103/PhysRevLett.98.140402}
}

@article{QuintinoVertesiBrunner2014,
  author = {Quintino, Marco T\'ulio and V\'ertesi, Tam\'as and Brunner, Nicolas},
  title = {Joint Measurability, {Einstein--Podolsky--Rosen} Steering, and {Bell} Nonlocality},
  journal = {Phys. Rev. Lett.}, volume = {113}, pages = {160402}, year = {2014},
  doi = {10.1103/PhysRevLett.113.160402}
}

@article{UolaBudroniGuhnePellonpaa2015,
  author = {Uola, Roope and Budroni, Costantino and G\"uhne, Otfried and Pellonp\"a\"a, Juha-Pekka},
  title = {One-to-One Mapping between Steering and Joint Measurability Problems},
  journal = {Phys. Rev. Lett.}, volume = {115}, pages = {230402}, year = {2015},
  doi = {10.1103/PhysRevLett.115.230402}
}

@article{TerhalHorodecki2000,
  author = {Terhal, Barbara M. and Horodecki, Pawe{\l}},
  title = {Schmidt number for density matrices},
  journal = {Phys. Rev. A}, volume = {61}, pages = {040301}, year = {2000},
  doi = {10.1103/PhysRevA.61.040301}
}

@article{MoroderGittsovichHuberUolaGuhne2016,
  author = {Moroder, Tobias and Gittsovich, Oleg and Huber, Marcus and Uola, Roope and G\"uhne, Otfried},
  title = {Steering Maps and Their Application to Dimension-Bounded Steering},
  journal = {Phys. Rev. Lett.}, volume = {116}, pages = {090403}, year = {2016},
  doi = {10.1103/PhysRevLett.116.090403}
}

@article{DesignolleSrivastavUolaValenciaMcCutcheonMalikBrunner2021,
  author = {Designolle, S\'ebastien and Srivastav, Vatshal and Uola, Roope and Herrera Valencia, Natalia and McCutcheon, Will and Malik, Mehul and Brunner, Nicolas},
  title = {Genuine High-Dimensional Quantum Steering},
  journal = {Phys. Rev. Lett.}, volume = {126}, pages = {200404}, year = {2021},
  doi = {10.1103/PhysRevLett.126.200404}
}

@article{deGoisPlavalaSchwonnekGuhne2023,
  author = {de Gois, Carlos and Pl\'avala, Martin and Schwonnek, Ren\'e and G\"uhne, Otfried},
  title = {Complete Hierarchy for High-Dimensional Steering Certification},
  journal = {Phys. Rev. Lett.}, volume = {131}, pages = {010201}, year = {2023},
  doi = {10.1103/PhysRevLett.131.010201}
}

@article{LoulidiNechita2021,
  author = {Loulidi, Faedi and Nechita, Ion},
  title = {The compatibility dimension of quantum measurements},
  journal = {J. Math. Phys.}, volume = {62}, pages = {042205}, year = {2021},
  doi = {10.1063/5.0028658}
}

@article{UolaKraftDesignolleMiklinTavakoliPellonpaaGuhneBrunner2021,
  author = {Uola, Roope and Kraft, Tristan and Designolle, S\'ebastien and Miklin, Nikolai and Tavakoli, Armin and Pellonp\"a\"a, Juha-Pekka and G\"uhne, Otfried and Brunner, Nicolas},
  title = {Quantum measurement incompatibility in subspaces},
  journal = {Phys. Rev. A}, volume = {103}, pages = {022203}, year = {2021},
  doi = {10.1103/PhysRevA.103.022203}
}

@article{IoannouSekatskiDesignolleJonesUolaBrunner2022,
  author = {Ioannou, Marie and Sekatski, Pavel and Designolle, S\'ebastien and Jones, Benjamin D. M. and Uola, Roope and Brunner, Nicolas},
  title = {Simulability of High-Dimensional Quantum Measurements},
  journal = {Phys. Rev. Lett.}, volume = {129}, pages = {190401}, year = {2022},
  doi = {10.1103/PhysRevLett.129.190401}
}

@article{JonesUolaCopeIoannouDesignolleSekatskiBrunner2023,
  author = {Jones, Benjamin D. M. and Uola, Roope and Cope, Thomas and Ioannou, Marie and Designolle, S\'ebastien and Sekatski, Pavel and Brunner, Nicolas},
  title = {Equivalence between simulability of high-dimensional measurements and high-dimensional steering},
  journal = {Phys. Rev. A}, volume = {107}, pages = {052425}, year = {2023},
  doi = {10.1103/PhysRevA.107.052425}
}

@article{MarciniakRutkowskiYinHorodeckiHorodecki2015,
  author = {Marciniak, Marcin and Rutkowski, Adam and Yin, Zhi and Horodecki, Micha{\l} and Horodecki, Ryszard},
  title = {Unbounded Violation of Quantum Steering Inequalities},
  journal = {Phys. Rev. Lett.}, volume = {115}, pages = {170401}, year = {2015},
  doi = {10.1103/PhysRevLett.115.170401}
}

@misc{KimZhangChitambarJungeLeditzky2026,
  author = {Kim, Chloe and Zhang, Yujie and Chitambar, Eric and Junge, Marius and Leditzky, Felix},
  title = {Compatibility of quantum instruments}, year = {2026},
  eprint = {2609.40266}, archivePrefix = {arXiv}, primaryClass = {quant-ph},
  url = {https://arxiv.org/abs/2609.40266}
}

@misc{ChitambarZhang2026,
  author = {Chitambar, Eric and Zhang, Yujie},
  title = {Destroying and Preserving Measurement Incompatibility over a Quantum Channel},
  year = {2026}, eprint = {2610.06642}, archivePrefix = {arXiv}, primaryClass = {quant-ph},
  url = {https://arxiv.org/abs/2610.06642}
}

@misc{ZhangChen2026,
  author = {Zhang, Yu-Xuan and Chen, Jing-Ling},
  title = {Preserving measurement incompatibility forces noiseless codes},
  year = {2026}, eprint = {2610.37347}, archivePrefix = {arXiv}, primaryClass = {quant-ph},
  url = {https://arxiv.org/abs/2610.37347}
}

@article{UolaMoroderGuhne2014,
  author = {Uola, Roope and Moroder, Tobias and G{\"u}hne, Otfried},
  title = {Joint Measurability of Generalized Measurements Implies Classicality},
  journal = {Phys. Rev. Lett.},
  volume = {113}, pages = {160403}, year = {2014},
  doi = {10.1103/PhysRevLett.113.160403}
}

@article{BluhmNechita2018,
  author = {Bluhm, Andreas and Nechita, Ion},
  title = {Joint measurability of quantum effects and the matrix diamond},
  journal = {J. Math. Phys.},
  volume = {59}, pages = {112202}, year = {2018},
  doi = {10.1063/1.5049125}
}

@article{MedendorpTorresRuizShalmEtAl2011,
  author = {Medendorp, Z. E. D. and Torres-Ruiz, F. A. and Shalm, L. K. and Tabia, G. N. M. and Fuchs, C. A. and Steinberg, A. M.},
  title = {Experimental characterization of qutrits using symmetric informationally complete positive operator-valued measurements},
  journal = {Phys. Rev. A}, volume = {83}, pages = {051801}, year = {2011},
  doi = {10.1103/PhysRevA.83.051801}
}

@article{PimentaMarquesMacielEtAl2013,
  author = {Pimenta, W. M. and Marques, B. and Maciel, T. O. and Vianna, R. O. and Delgado, A. and Saavedra, C. and P{\'a}dua, S.},
  title = {Minimum tomography of two entangled qutrits using local measurements of one-qutrit symmetric informationally complete positive operator-valued measure},
  journal = {Phys. Rev. A}, volume = {88}, pages = {012112}, year = {2013},
  doi = {10.1103/PhysRevA.88.012112}
}

@article{LuXiaChenEtAl2020,
  author = {Lu, Liangliang and Xia, Lijun and Chen, Zhiyu and Chen, Leizhen and Yu, Tonghua and Tao, Tao and Ma, Wenchao and Pan, Ying and Cai, Xinlun and Lu, Yanqing and Zhu, Shining and Ma, Xiao-Song},
  title = {Three-dimensional entanglement on a silicon chip},
  journal = {npj Quantum Information}, volume = {6}, pages = {30}, year = {2020},
  doi = {10.1038/s41534-020-0260-x}
}

@article{BluhmNechita2022,
  author = {Bluhm, Andreas and Nechita, Ion},
  title = {Maximal violation of steering inequalities and the matrix cube},
  journal = {Quantum},
  volume = {6},
  pages = {656},
  year = {2022},
  doi = {10.22331/q-2022-02-21-656},
  eprint = {2105.11302},
  archivePrefix = {arXiv},
  primaryClass = {quant-ph}
}

@article{TendickBudroniQuintino2026,
  author = {Tendick, Lucas and Budroni, Costantino and Quintino, Marco T{\'u}lio},
  title = {Strict hierarchy between {$n$}-wise measurement simulability, compatibility structures, and multi-copy compatibility},
  journal = {Quantum},
  volume = {10},
  pages = {2231},
  year = {2026},
  doi = {10.22331/q-2026-10-08-2231},
  eprint = {2506.21223},
  archivePrefix = {arXiv},
  primaryClass = {quant-ph}
}

@article{AchenbachBluhmLeppajarviNechitaPlavala2026,
  author = {Achenbach, Tim and Bluhm, Andreas and Lepp{\"a}j{\"a}rvi, Leevi and Nechita, Ion and Pl{\'a}vala, Martin},
  title = {Factorization of multimeters: a unified view on nonclassical quantum phenomena},
  journal = {Letters in Mathematical Physics},
  volume = {116},
  number = {3},
  pages = {56},
  year = {2026},
  doi = {10.1007/s11005-026-02088-2},
  eprint = {2504.19865},
  archivePrefix = {arXiv}
}

@article{BluhmEvertKlepMagronNechita2026,
  author = {Bluhm, Andreas and Evert, Eric and Klep, Igor and Magron, Victor and Nechita, Ion},
  title = {Inclusion constants for free spectrahedra with applications to quantum incompatibility},
  journal = {International Mathematics Research Notices},
  volume = {2026},
  number = {23},
  pages = {rnag255},
  year = {2026},
  doi = {10.1093/imrn/rnag255},
  eprint = {2512.17706},
  archivePrefix = {arXiv}
}

@misc{ToriiKuangBuscemi2026,
  author = {Torii, Kensei and Kuang, Jiaxi and Buscemi, Francesco},
  title = {From outcome exclusion to measurement simulation},
  year = {2026},
  eprint = {2611.31832},
  archivePrefix = {arXiv},
  primaryClass = {quant-ph},
  url = {https://arxiv.org/abs/2611.31832},
  note = {arXiv preprint, posted 24 November 2026}
}

@article{HeinosaariMiyaderaZiman2016,
  author = {Heinosaari, Teiko and Miyadera, Takayuki and Ziman, M{\'a}rio},
  title = {An invitation to quantum incompatibility},
  journal = {J. Phys. A: Math. Theor.},
  volume = {49}, number = {12}, pages = {123001}, year = {2016},
  doi = {10.1088/1751-8113/49/12/123001}
}

@article{HeinosaariKiukasReitzner2015,
  author = {Heinosaari, Teiko and Kiukas, Jukka and Reitzner, Daniel},
  title = {Noise robustness of the incompatibility of quantum measurements},
  journal = {Phys. Rev. A},
  volume = {92},
  pages = {022115},
  year = {2015},
  doi = {10.1103/PhysRevA.92.022115}
}

@article{DesignolleFarkasKaniewski2019,
  author = {Designolle, S{\'e}bastien and Farkas, M{\'a}t{\'e} and Kaniewski, J{\'e}drzej},
  title = {Incompatibility robustness of quantum measurements: a unified framework},
  journal = {New J. Phys.},
  volume = {21},
  pages = {113053},
  year = {2019},
  doi = {10.1088/1367-2630/ab5020}
}

@article{Designolle2026MostIncompatible,
  author = {Designolle, S{\'e}bastien},
  title = {Most incompatible measurements and sum-of-squares optimisation},
  journal = {New J. Phys.},
  volume = {28},
  number = {6},
  pages = {064509},
  year = {2026},
  doi = {10.1088/1367-2630/ae72ba},
  eprint = {2509.10381},
  archivePrefix = {arXiv},
  primaryClass = {quant-ph}
}

@misc{GoelBernalCobucciMcCutcheonMalikTavakoli2026,
  author = {Goel, Suraj and Bernal, Alexander and Cobucci, Gabriele and McCutcheon, Will and Malik, Mehul and Tavakoli, Armin},
  title = {Detecting high-dimensional entanglement with simple measurements},
  year = {2026},
  eprint = {2608.02439},
  archivePrefix = {arXiv},
  primaryClass = {quant-ph},
  url = {https://arxiv.org/abs/2608.02439}
}
\end{document}